\documentclass[11pt]{article}
\usepackage[letterpaper,margin=1in]{geometry}
\usepackage[T1]{fontenc}
\usepackage{lmodern,microtype}
\usepackage{amsmath,amssymb,amsthm}
\usepackage{booktabs,tabularx,array,enumitem,float}
\usepackage{xcolor,natbib}
\usepackage{graphicx}
\usepackage{caption}
\usepackage[most]{tcolorbox}
\usepackage{authblk}
\usepackage{hyperref}
\hypersetup{colorlinks=true,linkcolor=black,citecolor=black,urlcolor=blue,
  pdftitle={Prevalence Estimation from Imperfect Classifiers with Random Calibration}}
\definecolor{addition}{RGB}{25,75,165}
\definecolor{discussion}{RGB}{170,25,40}

\definecolor{revision}{RGB}{125,40,145}

\newcommand{\bpi}{\boldsymbol{\pi}}
\newcommand{\brho}{\boldsymbol{\rho}}
\newcommand{\bq}{\boldsymbol{q}}
\newcommand{\bone}{\boldsymbol{1}}

\newcommand{\diag}{\operatorname{diag}}
\newcommand{\Mult}{\operatorname{Multinomial}}
\newcommand{\Dir}{\operatorname{Dirichlet}}
\newcommand{\Simplex}{\Delta^{K-1}}
\newtheorem{proposition}{Proposition}
\newtheorem{assumption}{Assumption}
\theoremstyle{definition}

\theoremstyle{remark}

\numberwithin{equation}{section}
\setlist[itemize]{leftmargin=*,nosep}
\setlist[enumerate]{leftmargin=*,itemsep=2pt,topsep=3pt}
\renewcommand{\arraystretch}{1.12}
\definecolor{authorcheck}{RGB}{205,95,0}

\definecolor{SPcomment}{RGB}{0,120,120}

\title{\bfseries Benchmarking Calibration Methods for Prevalence Estimation from Imperfect Classifiers}
\author[1,$\dagger$]{Junhao Liang}
\author[2,$\dagger$]{Can Wang}
\author[1]{Yunjia Zhang}
\author[2]{Abhirup Datta}
\author[3]{Tyler H. McCormick}
\author[4]{Li Liu}
\author[1,$\ddagger$]{Haoyang Cao}
\author[5,$\ddagger$]{Sandipan Pramanik}
\author[2,6,$\ddagger$,*]{Yiqun T. Chen}
\affil[1]{Department of Applied Mathematics and Statistics, Johns Hopkins University, Baltimore, MD, USA}
\affil[2]{Department of Biostatistics, Johns Hopkins University, Baltimore, MD, USA}
\affil[3]{Department of Statistics and Department of Sociology, University of Washington, Seattle, WA, USA}
\affil[4]{Department of Population, Family and Reproductive Health, Johns Hopkins University, Baltimore, MD, USA}
\affil[5]{Department of Data Science, University of Mississippi Medical Center, Jackson, MS, USA}
\affil[6]{Department of Computer Science, Johns Hopkins University, Baltimore, MD, USA}
\affil[$\dagger$]{These authors contributed equally.}
\affil[$\ddagger$]{These authors jointly supervised this work.}
\affil[*]{Corresponding author: \nolinkurl{yiqunc@jhu.edu}}
\date{}

\begin{document}
\maketitle
\vspace{-2.5em}

\begin{abstract}
Using predictive models to estimate class prevalence could reduce labeling costs, but imperfect classifiers introduce systematic errors in the prevalence estimate without a calibration step. Existing calibration methods generally rely on two ingredients: (1) a randomly sampled calibration set with paired predicted and true labels, and (2) a stability assumption, either that the calibration set is representative of the target distribution or that the prediction error rates are the same in the calibration and target populations. To help practitioners choose among these methods, we synthesized and benchmarked nine frequentist and Bayesian procedures and compared their estimation error, interval coverage and width, and computational reliability. We show that many existing calibration methods can be viewed as the maximum likelihood estimator (MLE), which performs the best together with Bayesian quantification across simulations. We applied the procedures to cell type classification from images and cause-of-death determination from verbal autopsy data, which highlights challenges posed by a large number of classes and moderate prediction accuracy in real data.
\end{abstract}

\section{Introduction}
\label{sec:intro}

Many demographic and epidemiological problems involve estimating class prevalences, such as the proportion of a population with a disease, the fraction of deaths attributable to a given cause, or the proportion of cells of each type in a tissue. When true labels are available for large number of samples from the target population, prevalence can be estimated with high precision directly. In practice, however, ground-truth labels can be expensive to obtain (e.g., a set of laboratory tests to ascertain the cause of death, or a human expert to annotate cell types). On the other hand, the rise of machine learning (ML) and artificial intelligence (AI) has enabled analysts to obtain ML- and AI-assisted predictions of each label, which are often available at lower cost. Using these predicted labels as ground-truth, however, could lead to systematic errors in the prevalence estimation for imperfect classifiers. In particular, because the magnitude of the estimation error depends on both the class prevalence and the class mix, a high-accuracy classifier does not by itself guarantee an accurate prevalence estimate when its predictions are treated as ground truth. This problem parallels similar issues in other commonly used regression designs~\citep{wang2020methods,visokay2025}. While we focus on prevalence estimation in this work, many of our benchmarking results carry over to more general estimation problems.

Specifically, for an integer $K \ge 2$, let $Y \in \{1,\ldots,K\}$ denote a unit's true class and $\widehat Y \in \{1,\ldots,K\}$ its predicted class. We observe two independent samples:
\begin{equation}
\label{eq:setup}
\begin{aligned}
  \text{Target:}\quad      &(Y_r,\widehat Y_r)
    \stackrel{\mathrm{iid}}{\sim} P_T, \quad r=1,\ldots,N,\\
  \text{Calibration:}\quad &(Y_s,\widehat Y_s)
    \stackrel{\mathrm{iid}}{\sim} P_C, \quad s=N+1,\ldots,N+m.
\end{aligned}
\end{equation}
Only the predictions $\widehat Y_r$ are observed in the target sample, whereas both $Y_s$ and $\widehat Y_s$ are observed in the calibration sample. Because true labels are expensive to acquire, we assume throughout that typically $m \ll N$. Our goal is to provide an accurate estimate of the target class prevalences $\bpi=(\pi_1,\ldots,\pi_K)^\top$, where $\pi_i=P_T(Y=i)$, together with valid uncertainty quantification.

 We further consider two designs under \eqref{eq:setup} that determine how calibration data can be used for estimation on the target data. Under \emph{matched prevalence}, we have that $P_T=P_C$, i.e., the calibration units can be thought of as a random subsample of the target population. For example, a health and demographic surveillance site conducts verbal autopsy interviews for all deaths in a year, and physicians assign reference causes to a randomly chosen subset of these deaths. The reviewed deaths then have the same cause distribution as all deaths, so their reference labels are themselves a sample from $\bpi$.  In this case, we could use the sample estimate on the calibration data only, which would be an unbiased estimate but loses efficiency since it is based on only $m$ units and discard all predictions on the $N$ target units. The other scenario is \emph{label shift}, where $P_T\neq P_C$, i.e., the calibration units come from a population with a different class distribution. For example, in the cause-of-death application, the calibration sample could come from a study conducted in hospitals, whereas the target population includes all deaths. Naively using the cause distribution observed in hospitals would then overrepresent certain causes of death. Without additional structure, $\bpi$ is not identified, so consistent estimation is impossible in general. A common assumption in existing work is that the classifier makes the same mistakes for deaths from a given cause in both populations, i.e., the distribution of $\widehat Y$ given $Y$ is the same under $P_C$ and $P_T$. The calibration sample can then be used to estimate the misclassification rates to recover $\bpi$ in the target predictions. 

More generally, most existing calibration strategies operate under the setup in \eqref{eq:setup}, where we have access to randomly sampled set of paired predictions and true labels, alongside an assumption of stability: either that the calibration data reflects the target distribution (i.e., the matched prevalence setting) \citep{tenenbein1970,angelopoulos2023} or that error rates do not shift between populations \citep{saerens2002,forman2008,lipton2018,datta2021,fiksel2022}. Researchers generally assess these techniques with three metrics: the accuracy of the estimated class proportions, the empirical coverage of the intervals, and the interval width. Our goal is a comprehensive comparison of frequentist and Bayesian approaches, both as a methodological synthesis and in empirical performance, as such a comparison is largely absent from the multiclass prevalence literature.

\begin{figure}[!ht]
    \centering
    \includegraphics[width=\textwidth]{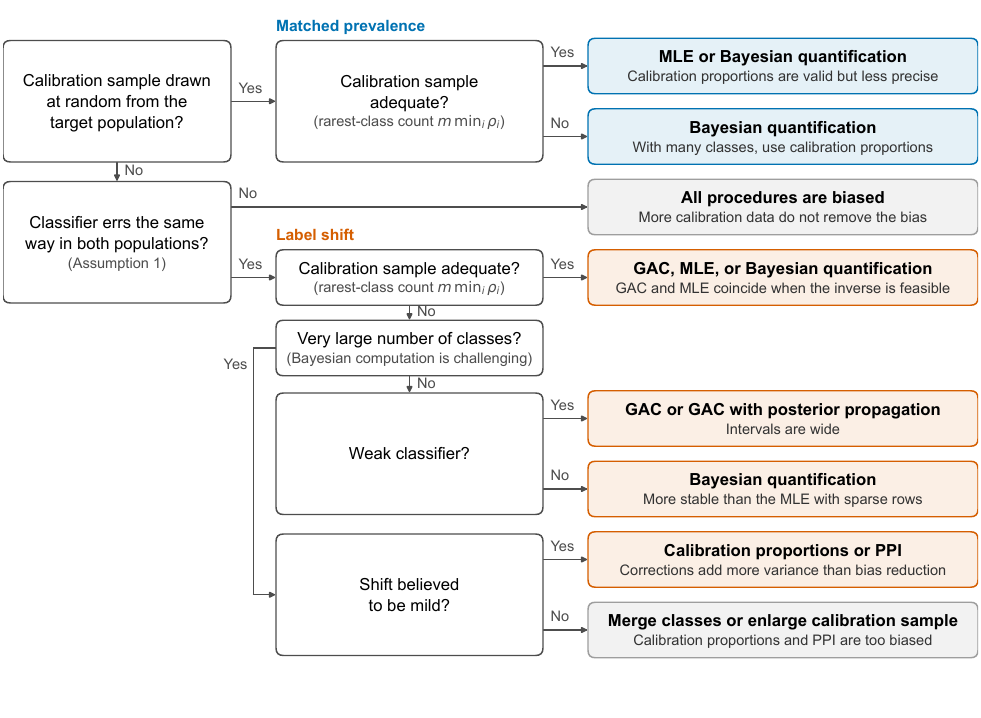}
    \caption{Guide for choosing a prevalence estimator. Blue boxes apply under matched prevalence, orange boxes under label shift, and grey boxes mark settings that none of the procedures studied here handles well. Bayesian here means Bayesian quantification with and without shrinkage.}
    \label{fig:workflow}
\end{figure}

We bridge this gap with the following contributions. First, we classify existing methods by the assumptions they make about two ingredients: how the classifier makes mistakes (summarized by its confusion matrix) and how the calibration sample is drawn (matched prevalence versus label shift). We bring together results derived separately in the double-sampling and quantification literatures. Under matched prevalence, we show that the double-sampling estimator of \citet{tenenbein1970,tenenbein1972}, also known as the inverse matrix method \citep{marshall1990}, is the maximum likelihood estimator (MLE) and is therefore asymptotically efficient. In particular, it is more efficient than inverting the confusion matrix \citep{morrissey1999,lyles2002} and than the prediction-powered inference (PPI) estimator \citep{angelopoulos2023}. It is also a special case of the power-tuned variant of PPI, with the difference that its optimal tuning parameter has a closed form. Under label shift, we show that, under mild conditions, the MLE coincides with the generalized adjusted count (GAC) estimator, which generalizes the classical Rogan--Gladen estimator \citep{rogan1978} to multiple classes. Second, we benchmark all procedures on estimation error, interval coverage and width, and computational reliability, under both designs and across a diverse set of realistic simulation settings (Sections~\ref{sec:simulation-design}--\ref{sec:numerical exp}). Finally, we translate the results into practical guidance for choosing a procedure (Figure~\ref{fig:workflow}).

\paragraph{Related work.}
Frequentist methods treat the error rates and target proportions as fixed unknowns and derive uncertainty from the sampling distribution of the resulting estimator. Binary misclassification correction dates back to the classic Rogan--Gladen estimator \citep{rogan1978}, which corrects the observed test-positive proportion using the test's sensitivity and specificity. When these are themselves estimated, confidence intervals must also account for their sampling error \citep{lang2014}.

In machine learning, estimating class proportions in an unlabeled sample is known as \emph{quantification} \citep{forman2008}. Adjusted-count methods extend the Rogan--Gladen correction to multiple classes using a confusion matrix estimated from labeled data \citep{firat2016,schumacher2025}. For binary quantification, the ratio estimator generalizes adjusted counting by allowing any function of the features in place of the classifier's hard predictions \citep{vaz2019}. Under label shift, black-box shift estimation uses the estimated confusion matrix to recover the ratio of target to source class prevalences and provides finite-sample error bounds \citep{lipton2018}; \citet{azizzadenesheli2019} regularize these ratios by shrinking them toward one, and \citet{tasche2019} derives confidence intervals for class prevalences under prior probability shift that account for the finite size of the labeled sample. Under matched prevalence, we can apply PPI to the special case of prevalence estimation to adjust each target predicted class proportion by the difference between the observed and predicted proportions for that class in the calibration
sample \citep{angelopoulos2023}. For label shift, they use the estimated confusion matrix to recover target class proportions and construct class-specific confidence intervals. \citet{chen2026} connect misclassification correction, PPI, and efficient inference for noisy binary labels under a shared population. Extensions of PPI tune the weight on the predictions \citep{angelopoulos2023ppi} and connect it to augmented inverse probability weighting (AIPW) \citep{gronsbell2024}; see \citet{salerno2025} for a review. We include standard PPI as a representative, as optimally tuned PPI estimator in the binary case coincides with the MLE~\citep{chen2026}. Recent work on inference with predicted labels has also considered the general problem of conducting inference outside prevalence estimation~\citep{chen2025,salerno2026}.

Bayesian methods tackle the calibration problem by placing priors on the error rates and class proportions estimateing them jointly, so uncertainty about the error rates carries into the posterior for the proportions. \citet{ziegler2024} formalize Bayesian quantification in this way and jointly modeled the target prevalence and the distribution of predictions within each true class. Recent proposals differ mainly in their priors: \citet{datta2021} used Dirichlet priors that shrink the confusion matrix toward the identity when calibration data are sparse; \citet{pramanik2025} pooled confusion matrices across countries through a hierarchical prior; and \citet{fiksel2022} proposed a generalized Bayesian method that accounts for dataset shift and comes with results on consistent estimation, valid interval coverage, and posterior concentration rates in large samples.

Few studies compare the two families directly. For binary prevalence estimation with an imperfect test, \citet{flor2020} found that frequentist and Bayesian procedures with similar point errors could differ substantially in interval coverage. In binary quantification, \citet{igiraneza2025} examined both coverage and interval width alongside absolute error, comparing Bayesian methods with estimators paired with bootstrap intervals. In a multiclass study under label shift, \citet{datta2021} compared their regularized Bayesian estimator with the MLE for cause-of-death fractions and found similar accuracy, with the Bayesian estimates offering improved precision when the sample sizes were small. We extend these comparisons in three ways: (i) we study multiclass prevalence under both matched prevalence and label shift, rather than binary prevalence or a single design; (ii) we evaluate interval coverage, interval width, and numerical reliability in addition to estimation error; and (iii) we compare nine procedures that span direct estimators, confusion-matrix corrections, maximum likelihood, and Bayesian models.

The rest of the paper is organized as follows. Section~\ref{sec:setup} defines the data, the two sampling designs, and the likelihood. Section~\ref{sec:methods} presents the estimators and the interval constructions. Section~\ref{sec:bias} compares their bias and consistency under the two designs. Sections~\ref{sec:simulation-design} and~\ref{sec:simulation-results} describe the simulation study and its results, and Section~\ref{sec:numerical exp} applies the methods to two real datasets. Section~\ref{sec:discussion} concludes. Proofs, implementation details, and additional results are in the Appendix.

\section{Problem setup}
\label{sec:setup}

Throughout the paper, we work under the data model in \eqref{eq:setup}. The estimand is the vector of target class proportions $\bpi=(\pi_1,\ldots,\pi_K)^\top$, with $\pi_i=P_T(Y=i)$, and we write $\brho=(\rho_1,\ldots,\rho_K)^\top$, with $\rho_i=P_C(Y=i)$, for the calibration class proportions. How the classifier makes mistakes in each population is summarized by its confusion matrix, the $K\times K$ matrix of conditional prediction probabilities
\[
M^{T}_{ij}=P_T(\widehat Y=j\mid Y=i), \qquad M^{C}_{ij}=P_C(\widehat Y=j\mid Y=i), \qquad i,j=1,\ldots,K.
\]
The predicted-class probability vectors can be written as $\bq_T=(M^{T})^\top\bpi$ and $\bq_C=(M^{C})^\top\brho$. Since $Y$ is never observed in the target sample, $M^{T}$ cannot be estimated directly, and we make the following assumption:
\begin{assumption}[Shared confusion matrix]
\label{ass:transport}
The target and calibration populations share the same confusion matrix, i.e., $M^{T}=M^{C}=M$.
\end{assumption}
{\color{blue}}
Under Assumption~\ref{ass:transport}, $\bq_T=M^\top\bpi$ and $\bq_C=M^\top\brho$. Under matched prevalence, the two populations coincide, so the assumption holds automatically. Under label shift, it underlies most existing methods \citep{lipton2018,datta2021,fiksel2022} and is often scientifically plausible. For example, deaths from the same cause tend to present similar symptoms in different populations, so a classifier based on reported symptoms errs at similar rates even when the distribution of causes differs.

\subsection{Sampling model and likelihood}
\label{sec:likelihood}
Let $\boldsymbol{V} = (V_1,\ldots,V_K)^\top$, where $V_j$ is the number of
target samples predicted to belong to class $j$. For the calibration set,
let $C = (C_{ij})_{i,j=1}^K$, where $C_{ij}$ is the number of samples with
true class $i$ and predicted class $j$. Its row sums
$n_i = \sum_{j=1}^K C_{ij}$ count calibration samples with true class $i$,
and its column sums $c_j = \sum_{i=1}^K C_{ij}$ count calibration samples with predicted class $j$. Write $\boldsymbol{n} = (n_1,\ldots,n_K)^\top$ and $\boldsymbol{c} = (c_1,\ldots,c_K)^\top$. Under \eqref{eq:setup}, we have  that
\begin{equation}
\boldsymbol V\sim\Mult(N,M^\top\bpi),\qquad
\boldsymbol n\sim\Mult(m,\brho),\qquad
C_{i\cdot}\mid\boldsymbol n\sim\Mult(n_i,M_{i\cdot}),
\label{eq:sampling}
\end{equation}
with $\boldsymbol V$ independent of $C$. The empirical proportions are
\begin{equation}
\widehat{\bq}_T=\boldsymbol V/N,\quad
\widehat{\bq}_C=\boldsymbol c/m,\quad
\widehat{\brho}=\boldsymbol n/m,\quad
\widehat M_{ij}=C_{ij}/n_i\quad(n_i>0).
\label{eq:empirical}
\end{equation}
We can write the joint likelihood of all the parameters as
\begin{equation}
L(\bpi,\brho,M)
\propto \prod_j(M^\top\bpi)_j^{V_j}
        \prod_i\rho_i^{n_i}\prod_{i,j}M_{ij}^{C_{ij}}.
\label{eq:likelihood}
\end{equation}
The three factors correspond to the target predictions, the calibration reference labels, and the calibration predictions within each reference class. 

Under label shift, $\brho$ is a free parameter, so the factor $\prod_i\rho_i^{n_i}$ carries no information about $(\bpi,M)$ and can be dropped, and the pair $(\boldsymbol V,C)$ is a sufficient statistic for $\bpi$. Under matched prevalence, $\brho=\bpi$, so the calibration labels inform $\bpi$ directly. Thus we obtain the simplified likelihood kernel for  $(\bpi,M)$ under label shift (LS) and matched prevalence (MP), respectively:
\begin{equation}
L_{\mathrm{LS}}(\bpi,M)\propto
\prod_j(M^\top\bpi)_j^{V_j}\prod_{i,j}M_{ij}^{C_{ij}},
\qquad
L_{\mathrm{MP}}(\bpi,M)\propto L_{\mathrm{LS}}(\bpi,M)\prod_i\pi_i^{n_i}.
\label{eq:two-likelihoods}
\end{equation}

\section{Estimation and inference methods}
\label{sec:methods}
We compare nine procedures for estimating target class proportions. The surveyed procedures differ in how they use the calibration information. Some rely on target predictions alone, some use calibration labels directly or to correct prediction errors, and others estimate the confusion matrix or jointly model the calibration data and target predictions. Table~\ref{tab:methods} in Section~\ref{sec:simulation-design} summarizes them.

\subsection{Estimators based on class proportions}
\label{sec:baselines}

\paragraph{Classify-and-count (CC).}
Because predicted classes are available for every unit in the large target sample, the simplest estimator, which we call classify-and-count (CC), treats the predictions as if they were the true classes:
\begin{equation}
\widehat{\bpi}_{\mathrm{CC}}=\widehat{\bq}_T.
\label{eq:cc}
\end{equation}

\paragraph{Calibration proportions.}
At the other end, the calibration-proportion estimator ignores the predictions entirely and uses only the small set of true classes in the calibration sample:
\begin{equation}
\widehat{\bpi}_{\mathrm{cal}}=\widehat{\brho}.
\label{eq:Calibration proportions}
\end{equation}

\paragraph{PPI.}
Prediction-powered inference (PPI) \citep{angelopoulos2023} is a general framework for valid and efficient estimation that combines a small set of true labels with predictions on a large unlabeled sample. In our setting, PPI starts from the predicted class proportions in the target sample and corrects them by the prediction error estimated in the calibration sample, that is, the difference between the true and predicted class proportions there. The corrected proportions $\widehat{\bq}_T+\widehat{\brho}-\widehat{\bq}_C$ need not live on the probability simplex $\Simplex=\{\boldsymbol p\in\mathbb R^K:p_i\geq0,\ \sum_ip_i=1\}$. Therefore, we add an extra projection step and compute the following estimator
\begin{equation}
\widehat{\bpi}_{\mathrm{PPI}}
=\underset{\boldsymbol p\in\Simplex}{\arg\min}\,
  \bigl\|\boldsymbol p-(\widehat{\bq}_T+\widehat{\brho}-\widehat{\bq}_C)\bigr\|_2^2.
\label{eq:ppi-projection}
\end{equation}
As an alternative to projection, \citet{fan2024} proposed a logit parameterization of the PPI estimator. 

\subsection{Generalized adjusted count}
\label{sec:gac}
Treating predictions as the true classes, as the CC estimator does, is generally biased unless the classifier is perfect. Let $M$ denote the confusion matrix, where $M_{ij}$ is the probability that a unit of true class $i$ is predicted as class $j$. The predicted class proportions in the target sample are then $\bq_T = M^\top \bpi$. This relationship motivates the generalized adjusted count (GAC) estimator \citep{firat2016,schumacher2025}, which estimates $M$ from the calibration pairs and undoes the confusion in the target predictions by applying the inverse of the estimated confusion matrix.

The estimated confusion matrix may be singular, and even when it is invertible, the resulting class proportions may fall outside the probability simplex. In our experiments, we therefore solve the following constrained least squares problem:
\begin{equation}
\widehat{\bpi}_{\mathrm{GAC}}=g(\widehat{\bq}_T,\widehat M^{\mathrm{u}}),
\qquad
g(\boldsymbol u,A)
=\underset{\boldsymbol p\in\Simplex}{\arg\min}\,
  \|\boldsymbol u-A^\top\boldsymbol p\|_2^2,
\label{eq:gac-map}
\end{equation}
which generalizes the matrix inversion solution. Here $\widehat M^{\mathrm{u}}$ has entries
\begin{equation}
\widehat{M}^{\mathrm{u}}_{ij} =
\begin{cases}
C_{ij}/n_i, & n_i > 0, \\
1/K,        & n_i = 0.
\end{cases}
\label{eq:uniform completion}
\end{equation}
When no calibration observation has true class $i$ ($n_i=0$), we set every entry in row $i$ to $1/K$, assigning equal probability to all $K$ predicted classes. 

When the minimizer is not unique, we select the one with the smallest $\ell_2$ norm, analogous to choosing the minimum-norm interpolator in regression \citep{hastie2022}.

\begin{proposition}[Uniqueness and inverse formula for the GAC map]
\label{prop:gac}
For every $\boldsymbol u$ and $A$, $g(\boldsymbol u,A)$ is well defined and unique. If $A$ is nonsingular and $(A^\top)^{-1}\boldsymbol u\in\Simplex$, then $g(\boldsymbol u,A)=(A^\top)^{-1}\boldsymbol u$.
\end{proposition}

The proof is in Appendix~\ref{app:proofs}. For $K=2$, GAC reduces to the classic Rogan--Gladen estimator \citep{rogan1978} clipped to $[0,1]$, with the diagonal entries of $\widehat M$ as the estimated sensitivity and specificity.

\paragraph{GAC with shrinkage.}
When a class has few calibration observations, the confusion matrix estimate of $\widehat M$ can be noisy. We extended the GAC with a shrinkage term that stabilizes each row by pulling it toward the corresponding row of a fixed, nearly accurate classifier with entries
\begin{equation}
H_{\epsilon,ij}=
\begin{cases}1-\epsilon,&i=j,\\ \epsilon/(K-1),&i\ne j,\end{cases}
\qquad 0<\epsilon<1.
\label{eq:anchor}
\end{equation}
In words, the prior has accuracy $1-\epsilon$ and spreads its errors evenly over the other classes. The shrunk matrix is
\begin{equation}
\widetilde M_{ij}=\frac{C_{ij}+\lambda H_{\epsilon,ij}}{n_i+\lambda},\qquad \lambda>0,
\label{eq:shrinkage}
\end{equation}
and GAC with shrinkage reports
\begin{equation}
\widehat{\bpi}_{\mathrm{GAC,shrink}}=g(\widehat{\bq}_T,\widetilde M)
=\underset{\boldsymbol p\in\Simplex}{\arg\min}\,
  \|\widehat{\bq}_T-\widetilde M^\top\boldsymbol p\|_2^2.
\label{eq:gac-shrinkage}
\end{equation}

\subsection{Maximum likelihood estimation}
\label{sec:mle}
GAC plugs in a confusion matrix estimated from the calibration pairs alone and does not use all the information the sampling design provides. The MLE instead estimates $\bpi$ and $M$ jointly by maximizing the likelihood functions in~\eqref{eq:two-likelihoods}. Propositions~\ref{prop:mle-mp} and~\ref{prop:inversion} state the MLE under matched prevalence and label shift settings, respectively.

\begin{proposition}[Matched prevalence MLE]
\label{prop:mle-mp}
Under matched prevalence, write $\bq=\bq_T=\bq_C$ and $B_{ij}=P(Y=i\mid\widehat Y=j)$ for $q_j>0$, so that $\bpi=B\bq$. The likelihood factorizes as
\begin{equation}
L_{\mathrm{MP}}\propto\prod_j q_j^{V_j+c_j}\prod_{i,j}B_{ij}^{C_{ij}},
\label{eq:reverse-likelihood}
\end{equation}
and an MLE of $\bpi$ is
\begin{equation}
\widehat{\bpi}_{\mathrm{MLE,MP}}
=\widehat B\widehat{\bq}_{\mathrm{pool}},\qquad
\widehat q_{\mathrm{pool},j}=\frac{V_j+c_j}{N+m},\qquad
\widehat B_{ij}=\frac{C_{ij}}{c_j}\quad(c_j>0).
\label{eq:matched-mle}
\end{equation}
The MLE of $\bpi$ is unique if and only if $c_j>0$
for every $j$ with $V_j>0$. If, in addition, all entries of $\bq$ and $B$ are positive and $m/(N+m)$ converges to a constant in $(0,1)$, $\widehat{\bpi}_{\mathrm{MLE,MP}}$ is asymptotically normal with the covariance~\eqref{eq:matched-avar}.
\end{proposition}
If $c_j=0$, the likelihood leaves $B_{\cdot j}$ unrestricted on the simplex. Following the approach used in~\eqref{eq:uniform completion}, we set $\widehat B_{ij}=1/K$ for all $i$. 

The proof is in Appendix~\ref{app:proofs}. The estimator in~\eqref{eq:matched-mle} is the double-sampling estimator of \citet{tenenbein1970,tenenbein1972}, and can be seen as a special case of the AIPW estimator with a saturated model for $Y$ given $\widehat Y$ \citep{gronsbell2024}. It also has a two-phase stratification interpretation \citep{neyman1938}: within each predicted class, the calibration labels estimate the reference-class proportions, and the pooled predictions determine the weight of that class. Because it does not invert $M$, the matched prevalence MLE is well defined for any confusion matrix and remains consistent even when $M$ is singular.

This form shows which information GAC leaves unused under matched prevalence.  GAC uses the calibration pairs to estimate $M$ and the target predictions alone to estimate $\bq$. The matched MLE also uses the calibration class counts $\boldsymbol n$, which inform $\bpi$ directly through the factor $\prod_i \pi_i^{n_i}$ in~\eqref{eq:two-likelihoods}, and pools predictions from both samples to estimate $\bq$.

Under label shift, the calibration labels follow $\brho$ and carry no information about $\bpi$, so the MLE and GAC use the same set of information, an intuition formalized in Proposition~\ref{prop:inversion}.

\begin{proposition}[Label shift MLE]
\label{prop:inversion}
Under label shift, the MLE of $\brho$ is $\widehat{\brho}=\boldsymbol n/m$, and the MLE of $(\bpi,M)$ maximizes $L_{\mathrm{LS}}$. If all $n_i>0$, $\widehat M$ is nonsingular, and $(\widehat M^\top)^{-1}\widehat{\bq}_T\in\Simplex$, the MLE of $\bpi$ is unique and
\begin{equation}
\widehat{\bpi}_{\mathrm{MLE,LS}}
=\widehat{\bpi}_{\mathrm{GAC}}
=(\widehat M^\top)^{-1}\widehat{\bq}_T.
\label{eq:feasible-inversion}
\end{equation}
\end{proposition}

The proof is in Appendix~\ref{app:proofs}. When the plug-in inverse is feasible, it maximizes the target and calibration factors of $L_{\mathrm{LS}}$ separately, so GAC and the MLE coincide. \citet{garg2020} related the plug-in inversion to maximum likelihood estimation with the confusion matrix held fixed at its estimate. Proposition~\ref{prop:inversion} extends this relation to a likelihood in which the calibration pairs also inform $M$.

When the plug-in inverse falls outside the simplex, GAC and the MLE generally differ. GAC holds the matrix fixed at $\widehat M^{\mathrm{u}}$ and minimizes squared error in prediction space. The MLE can instead move $M$ away from $\widehat M$, trading fit to the calibration pairs against fit to the target predictions. The MLE then has no closed form, and we maximize $L_{\mathrm{LS}}$ numerically by sequential least squares programming from several starting values, including the GAC solution. Because $L_{\mathrm{LS}}$ is not jointly concave in $(\bpi,M)$, the solution can be a local maximum.

\subsection{Bayesian quantification}
\label{sec:bayes}
Bayesian quantification uses the same likelihood as the MLE but adds prior information on $\bpi$ and $M$. 
A common choice is to use mutually independent priors, each uniform on its respective simplex,
\begin{equation}
\bpi\sim\Dir(\bone_K),\qquad
M_{i\cdot}\sim\Dir(\bone_K),\quad i=1,\ldots,K,
\label{eq:uniform-priors}
\end{equation}
which give the posterior
\begin{equation}
p(\bpi,M\mid\boldsymbol V,C)\propto
L_{\mathcal A}(\bpi,M)\,p(\bpi)\prod_i p(M_{i\cdot}),
\quad \mathcal A\in\{\mathrm{LS},\mathrm{MP}\}.
\label{eq:posterior}
\end{equation}
Under label shift, any independent proper prior on $\brho$ integrates out of the posterior for $(\bpi,M)$ (Appendix~\ref{app:bayes}), and the model is the discrete Bayesian quantification model of \citet{ziegler2024}. 

We use Stan to sample from the posterior distribution. The estimator is the posterior mean $\widehat{\bpi}_{\mathrm{Bayes}}=E(\bpi\mid\boldsymbol V,C)$. In finite samples, the uniform row priors add one pseudo-observation to every cell of $C$, which pulls the estimated confusion matrix toward the uninformative matrix $\bone_K\bone_K^\top/K$.

\paragraph{Bayesian quantification with shrinkage.}
This variant brings the idea of GAC with shrinkage into the Bayesian model \citep{datta2021}: the prior on each row of $M$ is centered at the confusion matrix of a nearly perfect classifier:
\begin{equation}
M_{i\cdot}\sim\Dir(\lambda H_{\epsilon,i\cdot}),
\label{eq:shrinkage-prior}
\end{equation}
which centers each row at the anchor $H$~\eqref{eq:anchor} with total prior weight $\lambda$. Given the calibration pairs alone, the posterior mean of $M$ is $\widetilde M$; unlike GAC with shrinkage, this variant then updates $M$ jointly with $\bpi$ using both samples. The estimator is its posterior mean 
\begin{equation}
\widehat{\bpi}_{\mathrm{Bayes,shrink}}
=E_{\mathrm{shrink}}(\bpi\mid\boldsymbol V,C).
\label{eq:shrinkage-estimator}
\end{equation}

\subsection{GAC with posterior propagation}
\label{sec:dirichlet}
GAC with posterior propagation keeps the GAC correction but replaces its two plug-in inputs, $\widehat{\bq}_T$ and $\widehat M$, by posterior draws, so that the uncertainty in both inputs propagates to the prevalence estimate. 

Unlike the joint Bayesian models, it treats the two inputs as independent. It places independent uniform Dirichlet priors on $\bq_T$ and on each row of $M$, and for $s=1,\ldots,S$ draws from the resulting conjugate posteriors and applies the correction,
\begin{equation}
\bq_T^{(s)}\sim\Dir(\boldsymbol V+\bone_K),\qquad
M_{i\cdot}^{(s)}\sim\Dir(C_{i\cdot}+\bone_K),\qquad
\bpi^{(s)}=g\bigl(\bq_T^{(s)},M^{(s)}\bigr).
\label{eq:propagation}
\end{equation}
The estimator approximates the posterior mean of $g(\bq_T,M)$ by the average of the draws,
\begin{equation}
\widehat{\bpi}_{\mathrm{GAC,posterior}}
=\frac{1}{S}\sum_{s=1}^{S}\bpi^{(s)}
=\frac{1}{S}\sum_{s=1}^{S}g\bigl(\bq_T^{(s)},M^{(s)}\bigr),
\label{eq:propagation-estimator}
\end{equation}
and intervals are equal-tailed quantiles of the $\bpi^{(s)}$. 

A row with no calibration observations is drawn from its prior. Because the two inputs are drawn independently, the draws need not satisfy $\bq_T=M^\top\bpi$ for any $\bpi$; the transformed draws are therefore not a posterior distribution for $\bpi$ under a joint model, and their quantiles carry no general coverage guarantee.

\subsection{Interval estimation}
\label{sec:intervals}
For CC and the calibration-proportion estimator, we use Clopper--Pearson intervals \citep{clopper1934}. For PPI, the two GAC procedures, and the MLE, we use two-sample percentile bootstrap intervals. For the Bayesian procedures and GAC with posterior propagation, we use the 2.5th and 97.5th percentiles of the corresponding draws as interval endpoints (Table~\ref{tab:methods}). Appendix~\ref{app:intervals} gives details and compares the bootstrap with Wald intervals for the matched prevalence MLE. Bayesian  interval estimates are constructed as equal-tailed credible intervals using posterior samples.

\section{Properties of the procedures}
\label{sec:bias}
We compare the statistical properties of the estimators in Section~\ref{sec:methods} below.

\begin{proposition}[Bias and consistency]
\label{prop:bias}
Suppose Assumption~\ref{ass:transport} and model~\eqref{eq:sampling} hold.
\begin{enumerate}[label=(\alph*), ref=\theproposition(\alph*)]
\item\label{prop:bias-a} The classify-and-count and calibration proportion estimators satisfy
\begin{equation}
\begin{aligned}
E(\widehat{\bpi}_{\mathrm{CC}})-\bpi&=(M^\top-I_K)\bpi,\\
E(\widehat{\bpi}_{\mathrm{cal}})-\bpi&=\brho-\bpi.
\end{aligned}
\label{eq:biases}
\end{equation}
\item\label{prop:bias-b} The shrunk matrix satisfies $E(\widetilde M_{i\cdot}\mid\boldsymbol n)-M_{i\cdot}=\{\lambda/(n_i+\lambda)\}(H_{\epsilon,i\cdot}-M_{i\cdot})$.
\item\label{prop:bias-c} Let $N,m\to\infty$ with all $\rho_i>0$. 
Under matched prevalence, the MLE is consistent for $\bpi$ even when $M$ is singular. If $M$ is nonsingular, GAC and the MLE are consistent for $\bpi$ under both matched prevalence and label shift.
\item\label{prop:bias-d} Under the same conditions, PPI estimator converges in probability to the Euclidean projection of $\bpi+(M^\top-I_K)(\bpi-\brho)$ onto $\Simplex$. Thus PPI is consistent under matched prevalence. Under label shift, if $\pi_i>0$ for every $i$, PPI is consistent if and only if $(M^\top-I_K)(\bpi-\brho)=0$. In addition, if $M$ is irreducible as a transition matrix, then this holds only when $\brho=\bpi$.
\item\label{prop:bias-e} If, in addition, all entries of $\bpi$ and $M$ are positive, $m/(N+m)$ converges to a constant in $(0,1)$, and, under label shift, $M$ is nonsingular, the posterior mean of each joint Bayesian procedure differs from the MLE of the same model by $o_p\{(N+m)^{-1/2}\}$.
\end{enumerate}
\end{proposition}

Proofs are in Appendix~\ref{app:proofs}. As expected, the bias of CC persists as the sample size grows under most parameter settings.  Calibration proportions estimate $\brho$, so they are unbiased for $\bpi$ under matched prevalence. PPI-based estimator is consistent under matched prevalence but generally does not converge to the ground truth under label shift settings; in particular, its asymptotic bias can be large if $\bpi$ and $\brho$ are substantially different and their difference is not in the null space of $M^\top - I_K$. The joint Bayesian procedures and the MLE are asymptotically equivalent, so we compare their finite-sample  performance in Sections~\ref{sec:simulation-results} and~\ref{sec:numerical exp}.

\section{Simulation study}
\label{sec:simulation-design}
We design and report the simulation study following \citet{morris2019}. The study compares the nine procedures in Table~\ref{tab:methods} on estimation error, interval coverage and width, and computational reliability. It also examines how these depend on the sampling design (matched prevalence or label shift), the calibration sample size, the accuracy and error pattern of the classifier, the number of classes, and shrinkage.

\paragraph{Data-generating mechanisms.}
\label{sec:sim-dgm}
In each replication, the target and calibration samples are generated independently as
\begin{equation}
\boldsymbol V\sim\Mult(N,M^\top\bpi),\qquad
C\sim\Mult\{m,\diag(\brho)M\},
\label{eq:simulation-dgp}
\end{equation}
where the second distribution is multinomial over the $K^2$ cells of $C$. Table~\ref{tab:sim_design} lists the simulation settings used in the main-text analyses. The target prevalence is imbalanced, with one class accounting for 80\% of the population, and under label shift the calibration prevalence over-represents the four minority classes. In both designs, the estimand is the target prevalence $\bpi$, and intervals target each component $\pi_i$ marginally at the nominal 95\% level.

\begin{figure}[tbp]
\centering
\includegraphics[width=\linewidth]{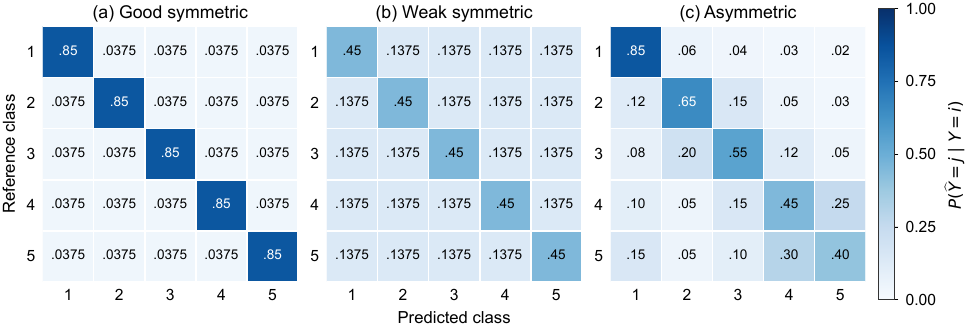}
\caption{Confusion matrices used in the five-class simulations. Each entry gives $P(\widehat Y=j\mid Y=i)$.}
\label{fig:confusion_matrices}
\end{figure}

Figure~\ref{fig:confusion_matrices} shows the confusion matrices for three classifiers. The good and weak classifiers differ in accuracy, but both are symmetric. For each reference class, all incorrect predictions are equally likely. For the asymmetric classifier, both accuracy and the pattern of errors vary by reference class. A second simulation uses $K=20$ classes, with $N=20000$ and $m=1000$, to examine settings in which the calibration sample is spread over many classes; under label shift, its calibration prevalence is close to the target prevalence (Table~\ref{tab:sim_design}, the shift is mild: $\|\brho-\bpi\|_1=0.054$, against 0.60 in the five-class simulations. Figure~\ref{fig:k20-confusion} shows its confusion matrix). Appendix~\ref{app:sensitivity-design} reports additional simulations with balanced and skewed target prevalences and smaller target samples ($N=500$; Table~\ref{tab:sensitivity-scenarios}).

\begin{table}[tbp]
\centering\small
\caption{Simulation settings.}
\label{tab:sim_design}
\begin{tabularx}{\linewidth}{@{}>{\raggedright\arraybackslash}p{0.30\linewidth}X@{}}
\toprule
Setting & Value\\
\midrule
\multicolumn{2}{@{}l}{\textit{Main simulations ($K=5$)}}\\
Target prevalence & $\bpi=(0.80,0.08,0.05,0.04,0.03)^\top$\\
Calibration prevalence & Matched prevalence: $\brho=\bpi$; label shift: $\brho=(0.50,0.20,0.15,0.10,0.05)^\top$\\
Classifiers (Figure~\ref{fig:confusion_matrices}) & Good symmetric, weak symmetric, asymmetric\\
Target sample size & $N=5000$\\
Calibration sample size & $m=1000$, $500$, $100$ (configurations C1--C3)\\
Replications & $R=1000$ per setting\\
\midrule
\multicolumn{2}{@{}l}{\textit{Simulation with $K=20$}}\\
Prevalences & $\bpi$ and $\brho$ in Appendix~\ref{app: k20-simulation}; under label shift, $\brho$ is close to $\bpi$\\
Classifier & One confusion matrix (Appendix~\ref{app: k20-simulation})\\
Sample sizes & $N=20000$, $m=1000$\\
Replications & $R=500$ per setting\\
\midrule
\multicolumn{2}{@{}l}{\textit{Estimation}}\\
Shrinkage & $\epsilon=0.05$, $\lambda=20$\\
Bootstrap intervals & 1500 two-sample resamples\\
GAC with posterior propagation & $S=4000$ sets of draws\\
Joint Bayesian procedures & Stan; four chains, each with 2000 warm-up and 4000 retained iterations\\
\bottomrule
\end{tabularx}
\end{table}

\paragraph{Methods.}
Table~\ref{tab:methods} lists the nine procedures and their interval constructions, and Table~\ref{tab:sim_design} gives their computational settings. For the shrinkage procedures, we aim to push the classifier toward one that is nearly perfect, so we set \(\epsilon=0.05\) to represent an anchor classifier with 95\% accuracy in each class. We chose \(\lambda=20\) because it falls within the range of expected calibration counts for the minority classes, giving the anchor more weight for classes with fewer observations. The joint Bayesian fits are retained only if they pass the convergence checks in Appendix~\ref{app:audit} (Table~\ref{tab:simulation-audit}).

\begin{table}[tbp]
\centering\small
\caption{Procedures compared, the information each uses, and their interval constructions.}
\label{tab:methods}
\begin{tabularx}{\linewidth}{@{}>{\raggedright\arraybackslash}p{0.27\linewidth}
  >{\raggedright\arraybackslash}X
  >{\raggedright\arraybackslash}p{0.22\linewidth}@{}}
\toprule
Procedure & Information used & Interval construction\\
\midrule
\multicolumn{3}{@{}l}{\textit{Frequentist procedures}}\\
Classify-and-count (CC) & Target prediction proportions & Clopper--Pearson\\
Calibration proportions & Calibration reference-label proportions & Clopper--Pearson\\
PPI & Target and calibration proportions; simplex projection & Percentile bootstrap\\
GAC & Confusion-matrix correction on the simplex & Percentile bootstrap\\
GAC with shrinkage & Same correction with row pseudocounts & Percentile bootstrap\\
MLE & Joint likelihood & Percentile bootstrap\\
\midrule
\multicolumn{3}{@{}l}{\textit{Bayesian procedures}}\\
Bayesian quantification & Joint likelihood; uniform Dirichlet priors & Equal-tailed posterior\\
Bayesian quantification with shrinkage & Joint likelihood; anchor-centered row priors & Equal-tailed posterior\\
GAC with posterior propagation & Separate posteriors for prediction proportions and confusion rows, mapped through GAC & Equal-tailed quantiles of transformed draws\\
\bottomrule
\end{tabularx}
\end{table}

\paragraph{Performance measures.}
\label{sec:simulation-measures}
Let $\widehat{\pi}_i^{(r)}$ and $[L_i^{(r)},U_i^{(r)}]$ be the estimate and the nominal 95\% interval for class $i$ in replication $r$. For each method and setting, we compute
\begin{equation}
\begin{aligned}
\ell_{1,r}&=\sum_{i=1}^{K}\bigl|\widehat{\pi}_i^{(r)}-\pi_i\bigr|,\\
\mathrm{Coverage}_r&=\frac{1}{K}\sum_{i=1}^{K}
     \mathbf{1}\bigl\{L_i^{(r)}\leq\pi_i\leq U_i^{(r)}\bigr\},\\
\mathrm{Width}_r&=\frac{1}{K}\sum_{i=1}^{K}\bigl(U_i^{(r)}-L_i^{(r)}\bigr),
\end{aligned}
\label{eq:performance-measures}
\end{equation}
Each measure is averaged over the replications in which the procedure succeeded, and the average of $\ell_{1,r}$ is the \emph{estimation error}. The \emph{success rate} is the proportion of replications in which a procedure returns finite estimates and complete intervals for all $K$ classes.

\section{Simulation results}
\label{sec:simulation-results}
\begin{figure}[tbp]
\centering
\captionsetup{font=small}
\includegraphics[width=\linewidth]{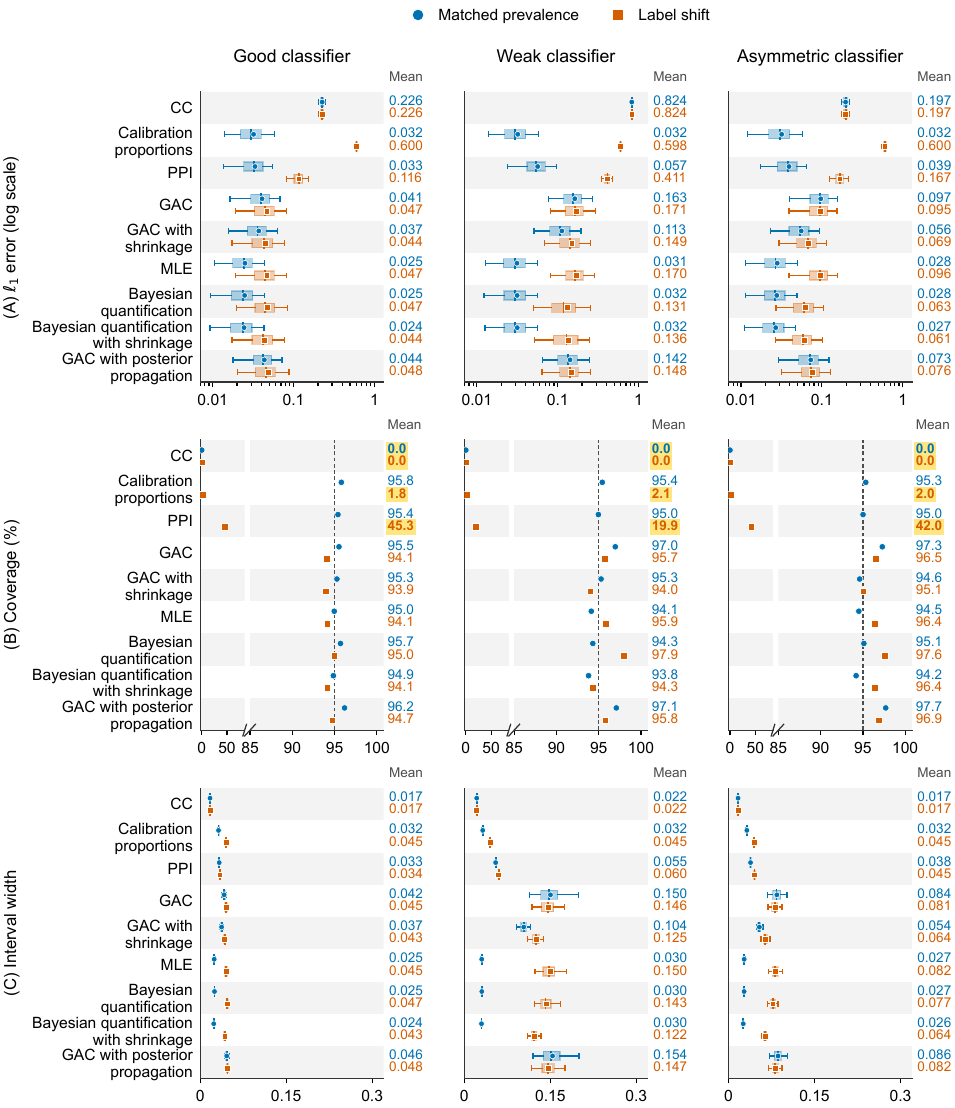}
\caption{$\ell_1$ error (A; log scale), coverage of nominal 95\% intervals (B), and mean interval width (C) of the nine procedures with the three classifiers of Figure~\ref{fig:confusion_matrices} ($N=5000$ and $m=1000$). Boxes show the distribution over replications, with markers at the means. Numbers at right are means, and coverage below 90\% is highlighted.}
\label{fig:sim-classifiers}
\end{figure}

\begin{figure}[tbp]
\centering
\captionsetup{font=small}
\includegraphics[width=\linewidth]{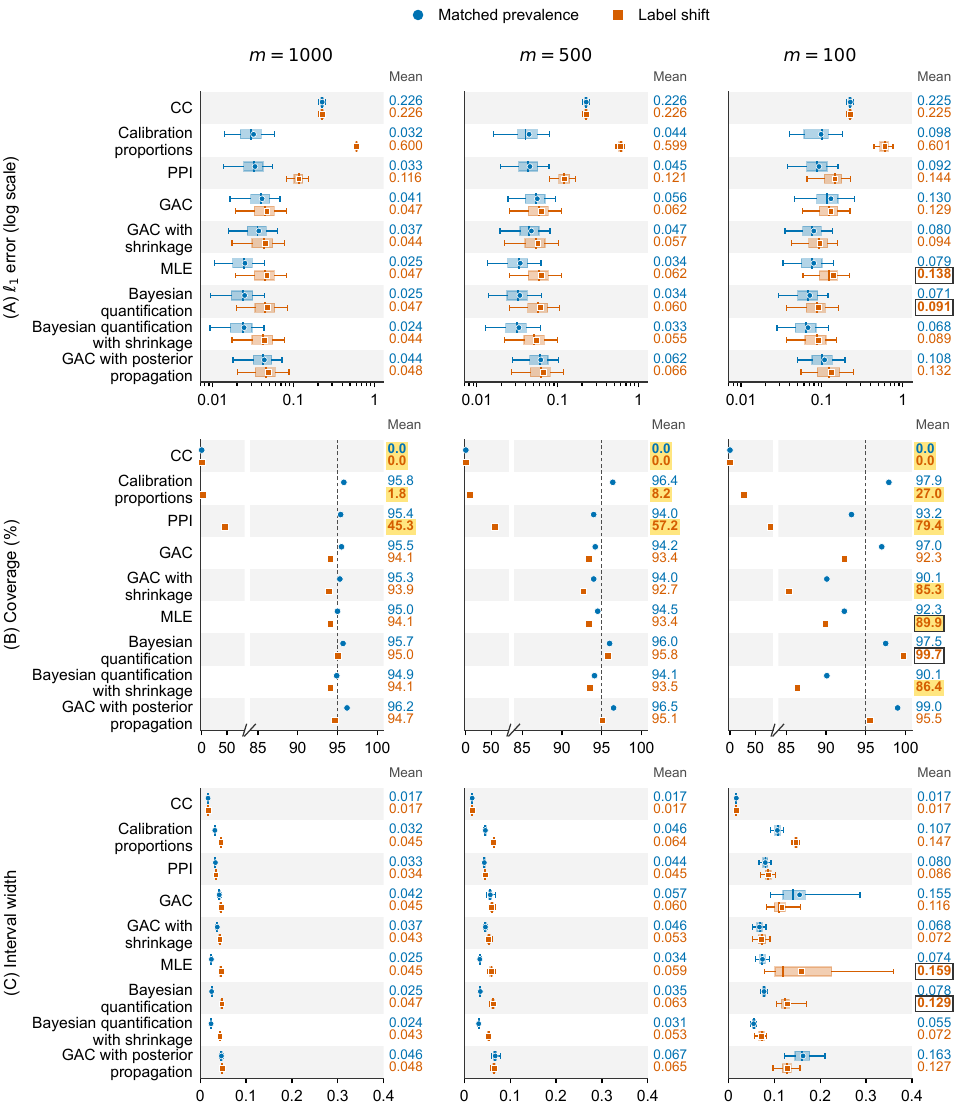}
\caption{Performance with the good classifier for calibration sample sizes $m=1000$, $500$, and $100$ ($N=5000$). Panels and summaries as in Figure~\ref{fig:sim-classifiers}. Coverage below 90\% is highlighted, and boxed values compare the MLE and Bayesian quantification under label shift at $m=100$.}
\label{fig:sim-calibration}
\end{figure}

Figure~\ref{fig:sim-classifiers} compares the procedures across the three classifiers with $m=1000$ calibration samples. Figure~\ref{fig:sim-calibration} varies calibration samples for the good classifier, and Tables~\ref{tab:sim-full-c1}--\ref{tab:sim-balanced} in Appendix~\ref{app:simulation-overview} report all settings with $K=5$. Table~\ref{tab:sim-m100} reports the three classifiers at $m=100$, where the procedures differed most, and Table~\ref{tab:k20-results} reports the simulation with $K=20$ classes.

\paragraph{Matched prevalence.}
Under matched prevalence, the MLE and Bayesian quantification were the most accurate procedures and had close to nominal coverage (Figure~\ref{fig:sim-classifiers}). With $m=1000$, their $\ell_1$ error was 0.025 with the good classifier and 0.028 with the asymmetric classifier, compared with 0.032 for the calibration proportions. With the weak classifier, their error (0.031--0.032) matched that of the calibration proportions, while the error of GAC was five times larger (0.163).

The MLE is asymptotically efficient, and Bayesian quantification is asymptotically equivalent to it. GAC uses the calibration sample only to estimate the confusion matrix, so it ignores the direct information that the calibration labels carry about $\bpi$. A less accurate classifier has a confusion matrix closer to singular, and inverting such a matrix possibly amplifies the errors in its estimate. The MLE and Bayesian quantification can instead fall back on the calibration labels. Their advantage over the calibration proportions therefore grew with classifier accuracy.

\paragraph{Label shift.}
In the five-class simulations with $m=1000$, only the procedures that correct through the confusion matrix kept nominal coverage under label shift. With the good classifier and $m=1000$, GAC, the MLE, and Bayesian quantification covered 94\%--95\% of the time, whereas PPI covered 45\% and the calibration proportions 2\% (Figure~\ref{fig:sim-classifiers}).

Because the calibration labels follow $\brho$ rather than $\bpi$, the calibration proportions and PPI are biased, and by Propositions~\ref{prop:bias-a} and~\ref{prop:bias-d} the bias does not shrink as the calibration sample grows. More calibration data only narrowed their intervals around the biased estimate, so the coverage of PPI fell from 79\% at $m=100$ to 45\% at $m=1000$ (Figure~\ref{fig:sim-calibration}). Without direct information from the calibration labels, by Proposition~\ref{prop:inversion}, the MLE coincides with GAC whenever the inversion is feasible, and the two had nearly the same $\ell_1$ error. The simulation with $K=20$ classes, described below, is an exception to this pattern.

\paragraph{Calibration sample size.}
Smaller calibration samples generally increased the $\ell_1$ error of every procedure that uses them. They also separated the MLE from Bayesian quantification, which had the same error under label shift with the good classifier at $m=1000$ (0.047). Reducing $m$ from 1000 to 100 nearly tripled the error of the MLE (to 0.138) and lowered its coverage to 89.9\%. The error of Bayesian quantification less than doubled (to 0.091), and its intervals became conservative (99.7\%; Figure~\ref{fig:sim-calibration}).

Under label shift with $m=100$, the two rarest classes have about five and ten calibration units in expectation, so their rows of the confusion matrix are poorly estimated. The MLE fits these noisy rows exactly and, by Proposition~\ref{prop:inversion}, equals the inverse of the noisy matrix whenever the inversion is feasible. Its intervals were wider than those of Bayesian quantification (0.159 versus 0.129) mainly because of a minority of very wide intervals, yet covered less often, so its undercoverage reflects poorly centered intervals rather than narrow ones. Bayesian quantification was less affected, plausibly because its prior holds a row with few or no calibration units near the uniform row instead of fitting it exactly or leaving it free. The same pull makes these rows similar to one another, so the target predictions say little about how prevalence is divided between the corresponding classes, and their posterior spreads according to the prior on $\bpi$; this would explain its conservative intervals.

We call the calibration sample \emph{adequate} when every class has enough calibration units to inform the quantities that involve it, and measure this by the count in the rarest class, $m\min_i \rho_i$, because all information in the calibration sample about class $i$ comes from its $n_i$ units.

\begin{table}[tbp]
\centering\footnotesize
\caption{Simulation results with a small calibration sample ($m=100$, $N=5000$). Entries are mean $\ell_1$ error, mean marginal coverage (\%), and mean marginal interval width.}
\label{tab:sim-m100}
\setlength{\tabcolsep}{3pt}
\begin{tabularx}{\linewidth}{@{}>{\raggedright\arraybackslash}Xrrr@{\hspace{12pt}}rrr@{\hspace{12pt}}rrr@{}}
\toprule
& \multicolumn{3}{c}{Good classifier} & \multicolumn{3}{c}{Weak classifier} & \multicolumn{3}{c}{Asymmetric classifier}\\
\cmidrule(lr){2-4}\cmidrule(lr){5-7}\cmidrule(l){8-10}
Method & $\ell_1$ & Cov. & Width & $\ell_1$ & Cov. & Width & $\ell_1$ & Cov. & Width\\
\midrule
\multicolumn{10}{@{}l}{\textit{(A) Matched prevalence}}\\
CC & 0.225 & 0.0 & 0.017 & 0.825 & 0.0 & 0.022 & 0.196 & 0.0 & 0.017 \\
Calibration proportions & 0.098 & 97.9 & 0.107 & 0.098 & 97.3 & 0.107 & 0.097 & 97.6 & 0.107 \\
PPI & 0.092 & 93.2 & 0.080 & 0.151 & 94.7 & 0.128 & 0.108 & 94.0 & 0.095 \\
GAC & 0.130 & 97.0 & 0.155 & 0.359 & 99.2 & 0.399 & 0.202 & 98.7 & 0.234 \\
GAC with shrinkage & 0.080 & 90.1 & 0.068 & 0.255 & 76.1 & 0.134 & 0.080 & 92.0 & 0.072 \\
MLE & 0.079 & 92.3 & 0.074 & 0.100 & 92.0 & 0.094 & 0.091 & 92.2 & 0.084 \\
Bayesian quantification & 0.071 & 97.5 & 0.078 & 0.104 & 94.5 & 0.097 & 0.074 & 96.9 & 0.079 \\
Bayesian quantification with shrinkage & 0.068 & 90.1 & 0.055 & 0.125 & 88.2 & 0.090 & 0.064 & 91.9 & 0.056 \\
GAC with posterior propagation & 0.108 & 99.0 & 0.163 & 0.307 & 99.2 & 0.466 & 0.115 & 99.1 & 0.184 \\
\midrule
\multicolumn{10}{@{}l}{\textit{(B) Label shift}}\\
CC & 0.225 & 0.0 & 0.017 & 0.825 & 0.0 & 0.022 & 0.196 & 0.0 & 0.017 \\
Calibration proportions & 0.601 & 27.0 & 0.147 & 0.600 & 27.8 & 0.147 & 0.602 & 28.0 & 0.147 \\
PPI & 0.144 & 79.4 & 0.086 & 0.434 & 61.0 & 0.161 & 0.204 & 78.5 & 0.117 \\
GAC & 0.129 & 92.3 & 0.116 & 0.378 & 97.8 & 0.396 & 0.198 & 97.5 & 0.190 \\
GAC with shrinkage & 0.094 & 85.3 & 0.072 & 0.379 & 62.7 & 0.151 & 0.101 & 87.6 & 0.081 \\
MLE & 0.138 & 89.9 & 0.159 & 0.514 & 96.9 & 0.550 & 0.219 & 96.8 & 0.266 \\
Bayesian quantification & 0.091 & 99.7 & 0.129 & 0.631 & 86.7 & 0.432 & 0.095 & 99.7 & 0.157 \\
Bayesian quantification with shrinkage & 0.089 & 86.4 & 0.072 & 0.393 & 65.7 & 0.157 & 0.090 & 91.9 & 0.081 \\
GAC with posterior propagation & 0.132 & 95.5 & 0.127 & 0.348 & 98.7 & 0.446 & 0.144 & 97.1 & 0.156 \\
\bottomrule
\end{tabularx}
\end{table}

\paragraph{Classifier accuracy and error pattern.}
Lower classifier accuracy generally increased prevalence estimation error. Under label shift with \(m=100\), switching from the good symmetric classifier to the asymmetric classifier increased the mean \(\ell_1\) error of the MLE from 0.138 to 0.219. Bayesian quantification was less sensitive to this change, with mean \(\ell_1\) error increasing only from 0.091 to 0.095 (Table~\ref{tab:sim-m100}).

The asymmetric classifier is least accurate for the two rarest classes, whose rows also rest on the fewest calibration units. The robustness of Bayesian quantification is consistent with its priors stabilizing these rows. The weak classifier at $m=100$ under label shift is the exception: the procedures that correct through the confusion matrix had errors of 0.35 to 0.63, and none estimated $\bpi$ accurately. Bayesian quantification had the largest of these errors, possibly because its priors pull an already nearly uniform confusion matrix further toward uniform, which carries no information about $\bpi$. GAC and GAC with posterior propagation kept nominal coverage only because their intervals were about 3.5 times as wide as with the good classifier.

\paragraph{Shrinkage.}
Shrinkage reduced the $\ell_1$ error when calibration samples were small, but lowered coverage. With the good classifier under matched prevalence at $m=100$, shrinkage reduced the error of GAC from 0.130 to 0.080, while its coverage fell from 97.0\% to 90.1\% (Figure~\ref{fig:sim-calibration}).

By Proposition~\ref{prop:bias-b}, shrinkage pulls each row of the confusion matrix toward the anchor, more strongly for rows with fewer calibration units. It thus trades variance for bias, and because the intervals reflect only the smaller variance, a lower $\ell_1$ error does not imply valid intervals. The loss of coverage is severe when the anchor misrepresents the classifier, as with the weak classifier (45\% accuracy, against the anchor's 95\%). Under label shift at $m=100$, coverage then fell to 63\% for GAC with shrinkage and 66\% for Bayesian quantification with shrinkage (Table~\ref{tab:sim-m100}).

\begin{table}[tbp]
\centering\footnotesize
\caption{Simulation results with $K=20$ classes ($N=20000$, $m=1000$, $R=500$). Entries are mean $\ell_1$ error, mean marginal coverage (\%), and mean marginal interval width.}
\label{tab:k20-results}
\setlength{\tabcolsep}{3pt}
\begin{tabularx}{\linewidth}{@{}>{\raggedright\arraybackslash}Xrrr@{\hspace{22pt}}rrr@{}}
\toprule
& \multicolumn{3}{c}{Matched prevalence} & \multicolumn{3}{c}{Label shift} \\
\cmidrule(lr){2-4}\cmidrule(l){5-7}
Method & $\ell_1$ & Cov. (\%) & Width & $\ell_1$ & Cov. (\%) & Width \\
\midrule
CC & 0.409 & 14.3 & 0.006 & 0.409 & 14.1 & 0.006 \\
Calibration proportions & 0.099 & 95.9 & 0.025 & 0.110 & 93.2 & 0.026 \\
PPI & 0.105 & 94.5 & 0.025 & 0.111 & 93.5 & 0.025 \\
GAC & 0.258 & 97.9 & 0.067 & 0.255 & 97.5 & 0.064 \\
GAC with shrinkage & 0.187 & 86.0 & 0.034 & 0.192 & 85.8 & 0.034 \\
MLE & 0.086 & 94.1 & 0.021 & 0.262 & 97.8 & 0.073 \\
Bayesian quantification & 0.088 & 95.3 & 0.022 & 0.285 & 97.1 & 0.078 \\
Bayesian quantification with shrinkage & 0.087 & 90.7 & 0.018 & 0.182 & 89.3 & 0.037 \\
GAC with posterior propagation & 0.290 & 91.2 & 0.078 & 0.295 & 89.9 & 0.076 \\
\bottomrule
\end{tabularx}
\end{table}

\paragraph{Number of classes.}
With $K=20$ classes, the matched prevalence results held. However, under mild label shift, the calibration proportions and PPI were more accurate than the procedures that correct through the confusion matrix. The calibration proportions and PPI had errors of 0.110 and 0.111, against 0.26 to 0.29 for GAC, the MLE, and Bayesian quantification.

With 20 classes, the confusion matrix has 380 free entries, and the rarest classes have only a few calibration units even with $m=1000$. Estimating these entries possibly adds more error than the bias of the calibration proportions and PPI, which is small here because the calibration and target prevalences are close.

\section{Real-data applications}
\label{sec:numerical exp}

We apply the nine procedures to two labeled datasets in which every record has a reference label: cell-type proportions in kidney tissue images from TissueMNIST \citep{yang2023}, and cause-of-death distributions from verbal autopsy (VA) data of the Population Health Metrics Research Consortium (PHMRC) \citep{murray2011}.

\subsection{Evaluation design}
\label{sec:app-design}
We split each dataset into two disjoint parts: one is used only to train the classifier, and the other, the evaluation pool, only for calibration and evaluation. Every prediction in the pool is therefore out of sample. In each replication, we randomly draw a target sample of $N$ records from the pool and hide their reference labels, and then we draw a calibration sample of $m$ records from the remaining records. Under matched prevalence, the calibration sample is a simple random sample; under label shift, it follows a specified class distribution $\brho$, with records selected at random within each class, so Assumption~\ref{ass:transport} holds by construction.

We take the class proportions of the evaluation pool as the true prevalence $\bpi$. All procedures are applied to the same samples, and performance is measured as in Section~\ref{sec:simulation-measures}.

\subsection{TissueMNIST}
\label{sec:tissuemnist}

\begin{figure}[tbp]
\centering
\includegraphics[width=\linewidth,height=0.6\textheight,keepaspectratio]{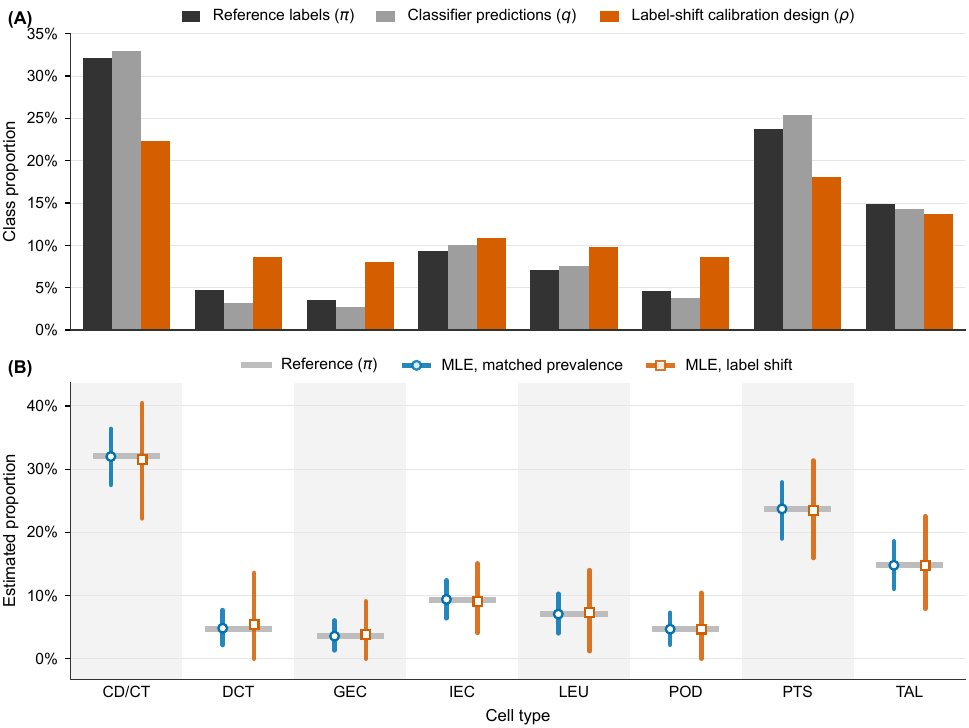}
\caption{TissueMNIST test set. (A)~Class proportions: reference labels ($\pi$),
AutoKeras predictions ($q$), and the calibration prevalence of the label-shift
design, $\rho_i=(\pi_i+1/8)/2$. (B)~MLE estimates under matched prevalence and
label shift ($N=5000$, $m=200$): open markers show the mean over 500
replications, vertical bars the 2.5th to 97.5th percentiles, and grey horizontal
bars $\pi$.}
\label{fig:tissue_overview}
\end{figure}

\paragraph{Data and design.}
TissueMNIST contains images of cells from the human kidney cortex, each labeled as one of eight cell types. The MedMNIST v2 benchmark used the official training and validation splits for AutoKeras and reported a mean test accuracy of 70.3\%. For our analysis, we used the test-set predictions from one of these runs, which achieved 72.7\% test accuracy. The official test set, consisting of 47,280 images, was used as our evaluation dataset. Each of $R=500$ replications uses $N=5000$ target and $m=200$ calibration records. Under label shift, the calibration prevalence is $\rho_i=(\pi_i+1/8)/2$. Because $1/8$ is the share of each class when all eight are equally common, this moves every class halfway toward equal representation, so rare cell types are over-represented and common ones under-represented (Figure~\ref{fig:tissue_overview}, $\|\brho-\bpi\|_1=0.33$). The calibration class counts are drawn from $\Mult(m,\brho)$.

\paragraph{Results.}
The TissueMNIST results agree with the simulations, but CC had the smallest $\ell_1$ error (Table~\ref{tab:Tissue-results}). Under matched prevalence, Bayesian quantification and the MLE had the smallest $\ell_1$ errors among the procedures with near-nominal coverage (0.101 and 0.107, with coverage of 96.1\% and 94.1\%), below the calibration proportions (0.135) and about half the error of GAC (0.223). Under label shift, the coverage of the calibration proportions fell from 96.3\% to 55.3\%, whereas GAC, the MLE, and Bayesian quantification kept coverage between 95\% and 98\%, and GAC and the MLE gave nearly identical results (0.206), as Proposition~\ref{prop:inversion} predicts.

The exception is CC, whose bias is small when misclassifications roughly offset each other (Proposition~\ref{prop:bias-a}), consistent with its small estimation error. However, because the Clopper--Pearson intervals reflect only sampling variability, the true prevalence is highly likely to fall outside this interval (coverage 41.5\%), even when the bias is small.

\begin{table}[tbp]
\centering\footnotesize
\caption{TissueMNIST results under matched prevalence and label shift ($N=5000$, $m=200$, $R=500$). Entries are mean $\ell_1$ error, mean marginal coverage (\%), and mean marginal interval width.}
\label{tab:Tissue-results}
\label{tab:Tissue-matched-results}
\label{tab:Tissue-transfer-results}
\setlength{\tabcolsep}{3pt}
\begin{tabularx}{\linewidth}{@{}>{\raggedright\arraybackslash}Xrrr@{\hspace{22pt}}rrr@{}}
\toprule
& \multicolumn{3}{c}{Matched prevalence} & \multicolumn{3}{c}{Label shift} \\
\cmidrule(lr){2-4}\cmidrule(l){5-7}
Method & $\ell_1$ & Cov. (\%) & Width & $\ell_1$ & Cov. (\%) & Width \\
\midrule
CC & 0.077 & 41.5 & 0.016 & 0.077 & 41.5 & 0.016 \\
Calibration proportions & 0.135 & 96.3 & 0.088 & 0.349 & 55.3 & 0.094 \\
PPI & 0.116 & 94.1 & 0.071 & 0.169 & 85.2 & 0.078 \\
GAC & 0.223 & 96.8 & 0.159 & 0.206 & 95.6 & 0.144 \\
GAC with shrinkage & 0.123 & 71.2 & 0.051 & 0.115 & 81.8 & 0.054 \\
MLE & 0.107 & 94.1 & 0.065 & 0.206 & 95.6 & 0.149 \\
Bayesian quantification & 0.101 & 96.1 & 0.066 & 0.192 & 97.6 & 0.145 \\
Bayesian quantification with shrinkage & 0.093 & 80.9 & 0.043 & 0.113 & 88.2 & 0.062 \\
GAC with posterior propagation & 0.212 & 96.8 & 0.153 & 0.252 & 92.0 & 0.145 \\
\bottomrule
\end{tabularx}
\end{table}

\subsection{Verbal autopsy}
\label{sec:va}

\paragraph{Data and design.}
A verbal autopsy (VA) is a structured interview with a relative or caregiver of the deceased about signs and symptoms before death; each record is one death with its interview responses, mostly yes/no answers about symptoms, from which a classifier predicts the cause. The adult PHMRC data \citep{murray2011} contain deaths from six sites in four countries whose reference causes were established using predefined clinical diagnostic criteria, covering $K=34$ causes. We train two classifiers, Tariff \citep{james2011} and CatBoost \citep{prokhorenkova2018}, on the deaths from five main study sites with 5,780 training examples; the 1,419 deaths from the remaining site, Uttar Pradesh (UP) serves as the target distribution. Each of $R=200$ replications uses $N=1000$ target and $m=200$ calibration deaths. Under label shift, the calibration prevalence is $\rho_i\propto w_i\pi_i$, with $w_i=3$ for eleven rare causes and $w_i=1$ for all others (Figure~\ref{fig:va_overview}; see Appendix~\ref{app:va_shift} for additional details).

Some causes have no deaths in the UP pool, so their true prevalence is zero, and an interval covers the  true prevalence only if its lower endpoint is exactly zero. While Clopper--Pearson and percentile bootstrap intervals can reach zero, the posterior intervals of the two joint Bayesian procedures cannot contain zero by construction, so we also report coverage over the causes with positive prevalence.

\paragraph{Results.}
In the VA data, calibration proportions and PPI performed consistently well under both designs (Tables~\ref{tab:va_matched} and~\ref{tab:va_shift}). Under matched prevalence, the MLE had the lowest $\ell_1$ error for both classifiers (0.247 and 0.235), a modest improvement over calibration proportions (0.256), but covered only 87.9\% and 87.5\% of the causes with positive prevalence. Under label shift, its error rose to 0.803 and 0.744, against 0.311 for the calibration proportions.

Several features of the VA data account for most of the differences from the simulations. With 200 calibration deaths across 34 causes, several rows of the confusion matrix were estimated from few observations. For a cause absent from the calibration sample, the data provide no direct estimate of its row. Inverting so noisy an estimate possibly adds more error than it removes, which would explain the large errors of GAC under both designs and of the MLE under label shift. 

Under matched prevalence, the MLE avoids the inversion but gains little over the calibration proportions, and its bootstrap intervals undercover because of the small calibration sample $m$. Bayesian quantification also lost its advantage, possibly because its uniform priors add 34 pseudo-observations to each row of the confusion matrix and outweigh the data. This might be mitigated by putting a weaker prior. 

Under label shift, different combinations of these rows and the cause proportions can fit the same target predictions, which limits the interpretation of the MLE errors. The joint Bayesian procedures did not meet the Markov chain Monte Carlo diagnostic criteria (Appendix~\ref{app:va_shift}). The shift was mild ($\|\brho-\bpi\|_1=0.18$) and up-weighted 11 rare causes, which may help explain why calibration proportions and PPI remained competitive, as in the $K=20$ simulation.

\begin{table}[tbp]
\centering
\caption{VA results under matched prevalence with two classifiers ($N=1000$, $m=200$, $R=200$).}
\label{tab:va_matched}
\small
\setlength{\tabcolsep}{4pt}
\renewcommand{\arraystretch}{1.08}
\begin{tabular}{@{}lrrrrrrrr@{}}
\toprule
& \multicolumn{4}{c}{Tariff}
& \multicolumn{4}{c}{CatBoost} \\
\cmidrule(lr){2-5}\cmidrule(lr){6-9}
Method
& $\ell_1$ & Cov. & Cov.$_+$ & Width
& $\ell_1$ & Cov. & Cov.$_+$ & Width \\
\midrule
CC
& 0.818 & 31.2 & 35.0 & 0.020
& 0.585 & 53.2 & 46.7 & 0.018 \\
Calibration proportions
& 0.256 & 98.6 & 98.4 & 0.047
& 0.256 & 98.6 & 98.4 & 0.047 \\
PPI
& 0.317 & 94.3 & 93.8 & 0.043
& 0.287 & 92.7 & 91.7 & 0.041 \\
GAC
& 0.751 & 79.9 & 89.6 & 0.073
& 0.585 & 82.7 & 91.9 & 0.086 \\
GAC with shrinkage
& 0.771 & 41.6 & 39.7 & 0.026
& 0.770 & 53.6 & 47.4 & 0.024 \\
MLE
&0.247 & 77.5 & 87.9 & 0.035
&0.235 & 77.2 & 87.5 & 0.035 \\
Bayesian quantification
& 0.316 & 80.5 & 91.2 & 0.039
& 0.435 & 69.8 & 79.1 & 0.039 \\
Bayesian quantification with shrinkage
& 0.445 & 54.6 & 61.9 & 0.027
& 0.357 & 60.5 & 68.5 & 0.023 \\
GAC with posterior propagation
& 0.523 & 99.9 & 99.9 & 0.162
& 0.660 & 89.8 & 88.5 & 0.133 \\
\bottomrule
\end{tabular}

\medskip
\begin{minipage}{\linewidth}
\footnotesize
\textit{Notes.}
Entries are mean $\ell_1$ error, mean marginal coverage (\%), and mean marginal interval width. Cov.\ includes all 34 causes; Cov.$_+$ includes only causes with positive prevalence in the UP pool.
\end{minipage}
\end{table}

\section{Discussion}
\label{sec:discussion}
We unified and evaluated commonly used estimators of class prevalence that combine an observed calibration sample with predictions, and we highlight three main takeaways. First, the sampling design determines which estimators are valid and efficient: under label shift, procedures that do not correct for misclassification through the confusion matrix are biased. Knowing whether a real-data application is closer to matched prevalence or to label shift can therefore guide the choice of estimator. Second, when the calibration sample is adequate, MLE and Bayesian quantification are among the most accurate estimators and achieve near-nominal coverage under both designs. When the class distribution is highly imbalanced, Bayesian quantification can be more stable than MLE, provided the classifier is reasonably strong. When classifier performance is poor, however, MLE is more numerically stable and gives better-calibrated results. Finally, low point-estimation error does not guarantee valid inference: shrinkage-based estimators can achieve lower error while their intervals undercover. Practitioners should therefore evaluate prevalence estimators on both accuracy and coverage.

The two real-data applications confirm these patterns and show where they break down. In TissueMNIST, our simulation results carried over directly to a real classifier. When the number of classes is large relative to the calibration sample, as in the VA data, the confusion matrix cannot be estimated reliably, and posterior sampling becomes highly challenging. Falling back on the calibration proportions may then be safer if the shift is believed to be mild, but if it may be large, none of the procedures we studied is reliable (Figure~\ref{fig:workflow}).

Our study has several limitations. Assumption~\ref{ass:transport} holds by design under matched prevalence, but under label shift it is a modeling assumption: every procedure that corrects through the confusion matrix requires it, and the data cannot verify it. In fact, if we view the unobserved true classes in the target sample as missing data, the assumption amounts to a missing-not-at-random assumption. Furthermore, when there are many classes and some have few or no calibration observations, the corresponding rows of the estimated confusion matrix have high variance. Merging such classes into broader groups, defined in advance with domain experts, could make the confusion matrix easier to estimate, at the cost of estimating prevalence only at the group level. We leave this to future work.

\section*{AI Use Statement}
We used ChatGPT-6 to make sentence-level edits in writing and to assist code debugging related to this project.

\section*{Acknowledgments}
This work was partially supported by Gates Foundation grant INV-094222 (AD, TM, LL, and YTC). TM, LL, and YTC were additionally supported by the \textit{Eunice Kennedy Shriver} National 
Institute of Child Health and Human Development (NICHD) of the National Institutes of Health 
(NIH) under Award Number R21HD119931, and TM and LL also under Award Number R01HD107015. YTC was also partially supported by a Faculty Innovation Fund award from the Johns Hopkins 
Bloomberg School of Public Health. A.D. and S.P. acknowledge funding from the Gates Foundation grants INV-034842 and INV-070577, the 2024 Johns Hopkins Data Science and
AI Institute Demonstration Projects Award. S.P. also acknowledges grant K99HD114884 from the \textit{Eunice Kennedy Shriver} NICHD of
the NIH. HC was partially supported by he DSAI and Department startup fund for early career faculty. The content is solely the responsibility of the authors  and does not represent the official views of the funding agencies.

\section*{Data availability statement}
The data that support the findings of this paper are publicly available.
TissueMNIST is part of MedMNIST v2 \citep{yang2023} (\url{https://medmnist.com})
and is derived from image set BBBC051 of the Broad Bioimage Benchmark Collection
(\url{https://bbbc.broadinstitute.org/BBBC051}). The PHMRC Gold Standard Verbal
Autopsy Data 2005--2011 \citep{murray2011} are available from the Global Health
Data Exchange (\url{https://ghdx.healthdata.org/node/110922}). The simulated data
are generated by the code at \url{https://github.com/yiqunchen/calibration-benchmark}, which reproduces all results in this paper.

\clearpage

\setlength{\bibsep}{4pt}
\bibliographystyle{plainnat}
\bibliography{refs}

\clearpage
\appendix
\section{Proofs and likelihood derivations}
\label{app:proofs}

\subsection{Proof of Proposition~\ref{prop:gac}}
The objective in~\eqref{eq:gac-map} is convex and continuous, and $\Simplex$ is convex and compact, so its minimizers over $\Simplex$ form a nonempty, convex, compact set. The squared norm is strictly convex and has exactly one minimizer on this set, so $g(\boldsymbol u,A)$ is well defined and unique whether or not $A$ is singular. If $A$ is nonsingular and $(A^\top)^{-1}\boldsymbol u\in\Simplex$, this point sets the objective to zero, and it is the only point that does, because $A^\top\boldsymbol p=\boldsymbol u$ has a unique solution. Hence $g(\boldsymbol u,A)=(A^\top)^{-1}\boldsymbol u$.\hfill$\square$

\subsection{Proof of Proposition~\ref{prop:mle-mp}}
\paragraph{Likelihood.} Under matched prevalence, both samples are drawn from the joint distribution $J_{ij}=P(Y=i,\widehat Y=j)$. The target sample contributes $\prod_jq_j^{V_j}$ with $q_j=\sum_iJ_{ij}$, and the calibration sample contributes $\prod_{i,j}J_{ij}^{C_{ij}}$. Writing $J_{ij}=q_jB_{ij}$ for $q_j>0$ turns the calibration factor into $\prod_jq_j^{c_j}\prod_{i,j}B_{ij}^{C_{ij}}$, which gives~\eqref{eq:reverse-likelihood}.

\paragraph{Maximization.} Since $J_{ij}=B_{ij}q_j$ can represent any joint probability table, we can maximize the factors in~\eqref{eq:reverse-likelihood} separately. Pooling the target and calibration prediction counts gives $\widehat{\bq}_{\mathrm{pool}}$. For each column with $c_j>0$,
the maximizer is $\widehat B_{\cdot j}=C_{\cdot j}/c_j$. Since $\bpi=B\bq$, an MLE of $\bpi$ is $\widehat B\widehat{\bq}_{\mathrm{pool}}$. The estimator~\eqref{eq:matched-mle} is also the AIPW estimator with outcome model $\widehat B_{\cdot j}$ for units predicted in class $j$: within each predicted class the calibration residuals $C_{\cdot j}-c_j\widehat B_{\cdot j}$ sum to zero, so the augmentation term vanishes and the estimator reduces to the average of the outcome model over all $N+m$ units, $\sum_j\widehat q_{\mathrm{pool},j}\widehat B_{\cdot j}$.

\paragraph{Uniqueness.} When $c_j=0$, the column $B_{\cdot j}$ is unrestricted and affects
$\widehat{\bpi}$ only if $V_j>0$. Thus the MLE of $\bpi$ is unique
exactly when every predicted class observed in the target sample also
appears among the calibration predictions. Otherwise, the uniform column
convention in Section~\ref{sec:mle} selects one maximizer.

\paragraph{Asymptotic normality.} Under the conditions of Proposition~\ref{prop:mle-mp}, the pooled counts satisfy $\boldsymbol V+\boldsymbol c\sim\Mult(N+m,\bq)$, and given $\boldsymbol c$, the columns $C_{\cdot j}\sim\Mult(c_j,B_{\cdot j})$ are independent. By the delta method,
\[
\widehat{\bpi}-\bpi=B(\widehat{\bq}_{\mathrm{pool}}-\bq)+\textstyle\sum_j q_j(\widehat B_{\cdot j}-B_{\cdot j})+o_p(m^{-1/2}),
\]
where the second term has mean zero given $(\boldsymbol V,\boldsymbol c)$ and is therefore uncorrelated with the first. Since $c_j/m\to q_j$, the central limit theorem and $B\bq=\bpi$ give asymptotic normality with covariance
\begin{equation}
\Sigma_{\mathrm{MP}}=\frac{B\diag(\bq)B^\top-\bpi\bpi^\top}{N+m}+\frac{\diag(\bpi)-B\diag(\bq)B^\top}{m}.
\label{eq:matched-avar}
\end{equation}

\subsection{Proof of Proposition~\ref{prop:inversion}}
Under label shift, $\brho$ enters the likelihood~\eqref{eq:likelihood} only through $\prod_i\rho_i^{n_i}$, which is maximized over $\Simplex$ at $\widehat{\brho}=\boldsymbol n/m$. The remaining factor is $L_{\mathrm{LS}}$.

Suppose all $n_i>0$. Each calibration row likelihood is uniquely maximized at $M_{i\cdot}=\widehat M_{i\cdot}$, and the target likelihood is maximized when $M^\top\bpi=\widehat{\bq}_T$.
If $\widehat M$ is nonsingular and $(\widehat M^\top)^{-1}\widehat{\bq}_T\in\Simplex$, then setting $M=\widehat M$ and $\bpi=(\widehat M^\top)^{-1}\widehat{\bq}_T$ simultaneously maximizes all factors. Any joint maximizer must
therefore attain each factor's maximum, and these conditions uniquely determine $M$ and $\bpi$. With all $n_i>0$, GAC uses $\widehat M^{\mathrm u}=\widehat M$, and Proposition~\ref{prop:gac} gives $\widehat{\bpi}_{\mathrm{GAC}}=(\widehat M^\top)^{-1}\widehat{\bq}_T$.\hfill$\square$

\subsection{Proof of Proposition~\ref{prop:bias}}
\paragraph{Part (a).} Under Assumption~\ref{ass:transport} and model~\eqref{eq:sampling}, $E(\widehat{\bq}_T)=M^\top\bpi$ and $E(\widehat{\brho})=\brho$. Subtracting $\bpi$ from the expectations of $\widehat{\bpi}_{\mathrm{CC}}=\widehat{\bq}_T$ and $\widehat{\bpi}_{\mathrm{cal}}=\widehat{\brho}$ gives~\eqref{eq:biases}.

\paragraph{Part (b).} Given $\boldsymbol n$, $C_{i\cdot}\sim\Mult(n_i,M_{i\cdot})$, so $E(C_{ij}\mid\boldsymbol n)=n_iM_{ij}$. Substituting into~\eqref{eq:shrinkage} gives $E(\widetilde M_{ij}\mid\boldsymbol n)=(n_iM_{ij}+\lambda H_{\epsilon,ij})/(n_i+\lambda)=M_{ij}+\{\lambda/(n_i+\lambda)\}(H_{\epsilon,ij}-M_{ij})$.

\paragraph{Part (c).} Let $N,m\to\infty$ with all $\rho_i>0$. By the strong law of large numbers, every $n_i\to\infty$, and $\widehat M\to M$, and $\widehat{\bq}_T\to\bq_T=M^\top\bpi$ almost surely; for large $m$, $\widehat M^{\mathrm u}=\widehat M$.

\emph{GAC} Under either design, $\rho_i>0$ for every $i$ implies that $n_i\to\infty$ and $\widehat M^{\mathrm{u}}\to M$ almost surely. Also, $\widehat{\bq}_T\to M^\top\bpi$ almost surely. If $M$ is nonsingular, $\bpi$ is the unique minimizer of the population GAC objective. Consistency of GAC follows by continuity of the objective and compactness of $\Simplex$.

\emph{Matched prevalence MLE.} Under matched prevalence, $\widehat{\bq}_{\mathrm{pool}}\to\bq$ and $\widehat B_{\cdot j}\to B_{\cdot j}$ almost surely for every $j$ with $q_j>0$. Columns with $q_j=0$ have zero pooled weight almost
surely. Hence $\widehat{\bpi}_{\mathrm{MLE,MP}}\to B\bq=\bpi$, regardless of the rank of $M$.

\emph{Label shift MLE.}
Let $(\widehat\bpi_{\mathrm{MLE,LS}},\widehat M_{\mathrm{MLE}})$ maximize $L_{\mathrm{LS}}$, and write $\widehat{\bq}_{T,\mathrm{MLE}}=\widehat M_{\mathrm{MLE}}^\top\widehat\bpi_{\mathrm{MLE,LS}}$. We show that $\widehat M_{\mathrm{MLE}}$ and $\widehat{\bq}_{T,\mathrm{MLE}}$ converge to $M$ and $\bq_T$, respectively.

By the multinomial likelihood ratio bound, fitting the target sample and each calibration row separately improves the total log-likelihood by only $O_p(1)$ over its value at the true parameters. The joint MLE does at least as well as the true parameters, so each of its fitted multinomial factors is within $O_p(1)$ of its own log-likelihood maximum. As $N$ and every $n_i$ grow, any fixed discrepancy from the true probabilities incurs a log-likelihood loss proportional to the corresponding sample size. Hence $\widehat{\bq}_{T,\mathrm{MLE}}\to\bq_T$ and $\widehat M_{\mathrm{MLE}}\to M$ in probability.

Since $M$ is nonsingular, $\widehat\bpi_{\mathrm{MLE,LS}}=(\widehat M_{\mathrm{MLE}}^\top)^{-1}\widehat{\bq}_{T,\mathrm{MLE}} \to (M^\top)^{-1}\bq_T=\bpi$ in probability, with the inverse well defined with probability tending to one.

\paragraph{Part (d).} Let $\bpi^*=\bpi+(M^\top-I_K)(\bpi-\brho)$ and let $P_\Delta$ denote Euclidean projection onto $\Simplex$. By the law of large numbers, the unprojected PPI estimator satisfies
\(
\widehat{\bq}_T+\widehat{\brho}-\widehat{\bq}_C
\;\longrightarrow\; M^\top\bpi+\brho-M^\top\brho=\bpi^*
\)
almost surely. Continuity of $P_\Delta$ gives $\widehat{\bpi}_{\mathrm{PPI}}\to P_\Delta(\bpi^*)$ almost surely. Under matched prevalence, $\brho=\bpi$, so this limit is $\bpi$.

If all $\pi_i>0$, the normal cone to $\Simplex$ at $\bpi$ is $\operatorname{span}(\bone_K)$. Since $\bpi^*-\bpi$ sums to zero, $P_\Delta(\bpi^*)=\bpi$ if and only if $\bpi^*=\bpi$, equivalently $(M^\top-I_K)(\bpi-\brho)=0$. Nonexpansiveness of $P_\Delta$ also gives $\|P_\Delta(\bpi^*)-\bpi\|_2\leq\|\bpi^*-\bpi\|_2$.

If $M$ is irreducible, the Perron--Frobenius theorem implies that the eigenspace of $M^\top$ for eigenvalue one is spanned by the stationary distribution $\boldsymbol s$ of $M$, whose entries are positive. Since $\bone_K^\top(\bpi-\brho)=0$ while $\bone_K^\top\boldsymbol s=1$, the condition $(M^\top-I_K)(\bpi-\brho)=0$ forces $\bpi=\brho$.

\paragraph{Part (e).}
Let $n=N+m$. Since $m/n\to\kappa\in(0,1)$, both samples contribute to the limiting Fisher information. Under matched prevalence, the calibration pairs identify the joint probability table. Under label shift, they identify $M$, and nonsingularity of $M$ gives the smooth inverse $\bpi=(M^\top)^{-1}\bq_T$. Thus, at the stated interior
parameter, both models are regular in local simplex coordinates.

For either Dirichlet prior, the density is positive and continuous at the true parameter. The Bernstein--von Mises approximation therefore gives a centered normal limit for the posterior distribution of $\sqrt{n}(\bpi-\widehat{\bpi}_{\mathrm{MLE}})$, where the MLE is taken under the same model \citep{vandervaart1998}.
The local quadratic likelihood bound and exponential likelihood decay outside a neighborhood of the true parameter ensure convergence of the first posterior moment. Hence
\[
  \mathbb{E}[\bpi\mid\boldsymbol V,C]
  -\widehat{\bpi}_{\mathrm{MLE}}
  =o_p\bigl((N+m)^{-1/2}\bigr).
\]
\hfill$\square$

\section{Interval constructions}
\label{app:intervals}
Clopper--Pearson intervals are exact for a binomial proportion, so we use them for the two estimators that are sample proportions. The two-sample percentile bootstrap applies to any estimator that is projected onto the simplex or computed numerically, so we use it for PPI, the two GAC procedures, and both MLEs.

\subsection{Clopper--Pearson intervals}
For $x$ successes in $s\geq1$ independent observations, let $Q_u^{\mathrm{Beta}}(a,b)$ denote the $u$-quantile of the $\operatorname{Beta}(a,b)$ distribution. The $1-\alpha$ Clopper--Pearson interval \citep{clopper1934} has endpoints
\begin{equation}
\begin{aligned}
L(x,s)&=\begin{cases}0,&x=0,\\
Q_{\alpha/2}^{\mathrm{Beta}}(x,s-x+1),&x>0,\end{cases}\\
U(x,s)&=\begin{cases}1,&x=s,\\
Q_{1-\alpha/2}^{\mathrm{Beta}}(x+1,s-x),&x<s.\end{cases}
\end{aligned}
\label{eq:cp}
\end{equation}

CC uses $(x,s)=(V_i,N)$ and calibration proportions use $(x,s)=(n_i,m)$. Binomial test inversion gives coverage at least $1-\alpha$ for $q_{T,i}$ and $\rho_i$, respectively, including zero counts. It does not transfer this guarantee to a different parameter $\pi_i$.

\subsection{Two-sample percentile bootstrap}
\label{app:bootstrap}
Each bootstrap replicate resamples the target predictions and the calibration pairs independently:
\begin{equation}
\boldsymbol V^*\sim\Mult(N,\widehat{\bq}_T),\qquad
\operatorname{vec}(C^*)\sim\Mult\!\left(m,\frac{\operatorname{vec}(C)}{m}\right).
\label{eq:bootstrap}
\end{equation}
Resampling the pairs jointly keeps $m$ fixed and lets the class counts $\boldsymbol n^*$ vary, as they do under the sampling model~\eqref{eq:sampling}. Each procedure is then refitted to $(\boldsymbol V^*,C^*)$:

For PPI, project the raw residual estimate in each resample. Refit GAC using $g(\widehat{\bq}_T^*,\widehat M^{\mathrm{u}*})$, with empty rows set to $\bone_K^\top/K$; and refit GAC with shrinkage using $g(\widehat{\bq}_T^*,\widetilde M^*)$, where $\widetilde M^*$ is~\eqref{eq:shrinkage} computed from $C^*$. For matched prevalence MLE, recompute~\eqref{eq:matched-mle} in each resample. For label shift MLE, numerical maximize $L_{\mathrm{LS}}$, with the original estimate among the starting values.

Let $\mathcal B$ be the set of replicates whose refit returns a finite estimate for all $K$ classes, and let $Q_u$ denote an empirical $u$-quantile. The interval for $\pi_i$ is
\begin{equation}
\left[
Q_{\alpha/2}\{\widehat\pi_i^{*(b)}:b\in\mathcal B\},\quad
Q_{1-\alpha/2}\{\widehat\pi_i^{*(b)}:b\in\mathcal B\}
\right].
\label{eq:percentile}
\end{equation}
We draw 1500 replicates, do not redraw failed ones, and report the interval only if $|\mathcal B|\geq1200$; otherwise, the interval is recorded as unavailable.

\subsection{Wald intervals for the matched prevalence MLE}
\label{app:wald}
Replacing $B$ and $\bq$ in~\eqref{eq:matched-avar} by $\widehat B$ and $\widehat{\bq}_{\mathrm{pool}}$ gives the plug-in estimate
\begin{equation}
\widehat\Sigma_{\mathrm{MP}}
=\frac{\widehat B\diag(\widehat{\bq}_{\mathrm{pool}})\widehat B^\top-\widehat\bpi\widehat\bpi^\top}{N+m}
 +\frac{\diag(\widehat\bpi)-\widehat B\diag(\widehat{\bq}_{\mathrm{pool}})\widehat B^\top}{m},
\label{eq:matched-plugin}
\end{equation}
with $\widehat\bpi=\widehat{\bpi}_{\mathrm{MLE,MP}}$. The Wald interval is $\widehat\pi_i\pm z_{1-\alpha/2}\widehat\Sigma_{\mathrm{MP},ii}^{1/2}$, without truncation to $[0,1]$.

Table~\ref{tab:wald_bootstrap} compares Wald and percentile bootstrap intervals. We counted a replication as successful if all class-specific intervals lay within $[0,1]$. Only 16.8\% of replications met this criterion for Wald intervals, since lower bounds for rare classes often fell below zero. Bootstrap intervals met the criterion in every replication. Coverage and width appeared similar, but the Wald summaries included only successful replications, limiting direct comparison. We therefore use percentile bootstrap intervals for both MLEs.

\begin{table}[H]
\centering\small
\caption{Wald and percentile bootstrap intervals for the matched prevalence MLE with the weak classifier under matched prevalence, $N=5000$, and $m=100$.}
\label{tab:wald_bootstrap}
\begin{tabular}{lrrr}
\toprule
Interval & Coverage (\%) & Width & Success rate (\%)\\
\midrule
Wald & 93.7 & 0.096 & 16.8\\
Percentile bootstrap & 92.0 & 0.094 & 100.0\\
\bottomrule
\end{tabular}
\end{table}

\section{Bayesian calculations and posterior summaries}
\label{app:bayes}

\subsection{Eliminating calibration prevalence}
Under label shift, suppose the prior factorizes as $p(\brho)p(\bpi)p(M)$, with $p(\brho)$ proper. By~\eqref{eq:likelihood}, the joint posterior factorizes as
\begin{equation}
p(\brho,\bpi,M\mid\boldsymbol V,C)\propto
p(\brho)\prod_i\rho_i^{n_i}
p(\bpi)p(M)L_{\mathrm{LS}}(\bpi,M),
\label{eq:rho-integral}
\end{equation}
so $\brho$ and $(\bpi,M)$ are independent posterior. Integrating over $\brho$ multiplies the second factor by the constant $\int_{\Simplex}\prod_i\rho_i^{n_i}p(\brho)\,d\brho$. This constant is finite. The marginal posterior of $(\bpi,M)$ is therefore proportional to $p(\bpi)p(M)L_{\mathrm{LS}}(\bpi,M)$ for every such prior, and the calibration class counts $\boldsymbol n$ inform only $\brho$.

Under matched prevalence, $\brho=\bpi$ is a single parameter with a single prior. The factor $\prod_i\pi_i^{n_i}$ then stays in the posterior, which is proportional to $p(\bpi)p(M)L_{\mathrm{MP}}(\bpi,M)$.

\subsection{Conjugate posteriors}
The Dirichlet distribution is conjugate to the multinomial likelihood. GAC with posterior propagation uses independent $\Dir(\bone_K)$ priors for $\bq_T$ and each row $M_{i\cdot}$, updating them separately with $\boldsymbol V$ and $C_{i\cdot}$, respectively. This gives the draws in~\eqref{eq:propagation} without imposing $\bq_T=M^\top\bpi$ at the sampling stage.

Under the anchor-centered prior~\eqref{eq:shrinkage-prior}, the same calculation for the calibration pairs alone gives
\[
M_{i\cdot}\mid C_{i\cdot}\sim\Dir(C_{i\cdot}+\lambda H_{\epsilon,i\cdot}),\qquad
\widetilde E(M_{ij}\mid C_{i\cdot})=\frac{C_{ij}+\lambda H_{\epsilon,ij}}{n_i+\lambda}=\widetilde M_{ij},
\]
because each row of $H_\epsilon$ sums to one. GAC with shrinkage therefore plugs in the calibration-only posterior mean of $M$ under this prior.

\subsection{Posterior sampling and summaries}
In the joint models, we sample the posterior with Stan \citep{carpenter2017}, using four chains, each with 2000 warm-up and 4000 retained iterations. GAC with posterior propagation uses 4000 independent sets of draws from~\eqref{eq:propagation}. Table~\ref{tab:simulation-audit} gives the convergence checks and acceptance rules for both.
From the $S$ retained prevalence draws, we report
\begin{equation}
\widehat\bpi=\frac1S\sum_{s=1}^S\bpi^{(s)},\qquad
I_i=\left[Q_{\alpha/2}\{\pi_i^{(s)}\}_{s=1}^S,\,
          Q_{1-\alpha/2}\{\pi_i^{(s)}\}_{s=1}^S\right].
\label{eq:draw-summaries}
\end{equation}

\section{Simulation implementation and additional results}
\label{app:audit}

\subsection{Sensitivity checks and full simulation grid}
\label{app:sensitivity-design}
The sensitivity checks use the same data-generating mechanism, classifier
matrices and estimation procedures as the main comparisons. Under matched
prevalences, we additionally consider
\[
\begin{aligned}
\bpi^{\mathrm{bal}}&=(0.20,0.20,0.20,0.20,0.20)^\top,\\
\bpi^{\mathrm{skew}}&=(0.50,0.20,0.15,0.10,0.05)^\top.
\end{aligned}
\]
Table~\ref{tab:sensitivity-scenarios} lists these additional scenarios.
Together with the six main scenarios in
Table~\ref{tab:sim_design}, they give eleven scenarios. The skewed
and balanced target checks concern matched prevalences only; all saved
label-shift scenarios retain the imbalanced target and skewed calibration prevalence.

\begin{table}[H]
\centering\small
\caption{Additional matched prevalence scenarios for sensitivity checks.}
\label{tab:sensitivity-scenarios}
\begin{tabular}{lll}
\toprule
Target $\bpi$ & Calibration $\brho$ & Classifier\\
\midrule
Balanced & Balanced & Good\\
Balanced & Balanced & Asymmetric\\
Skewed & Skewed & Good\\
Skewed & Skewed & Weak\\
Skewed & Skewed & Asymmetric\\
\bottomrule
\end{tabular}
\end{table}

All eleven scenarios are evaluated at C1--C3 ($N=5000$ with $m=1000$, $500$, and $100$) and at three smaller-target configurations:
C4 has $(N,m)=(500,1000)$, C5 has $(N,m)=(500,500)$, and C6 has $(N,m)=(500,100)$. C1 versus C4,
C2 versus C5, and C3 versus C6 vary target size while holding calibration size fixed. The
full grid contains 66 settings, each with 1000 recorded replications.
Results appear in Appendix~\ref{app:simulation-overview}, including the
limited-calibration comparisons for weak and asymmetric classifiers that
are not shown in the two main figures. The saved K=5 results were produced with the settings in
Table~\ref{tab:simulation-audit}.

\begin{table}[tbp]
\centering\small
\caption{Computational settings and reporting rules used for the
simulation results.}
\label{tab:simulation-audit}
\begin{tabularx}{\linewidth}{@{}p{0.24\linewidth}X@{}}
\toprule
Component & Setting or reporting rule\\
\midrule
MLE intervals & Two-sample percentile bootstrap under both models\\
Bootstrap acceptance & Attempt 1500 resamples; require at least 1200 usable
estimates and use all successful fits; no retries\\
GAC matrix handling & Uniform empty rows; constrained fits permit singular
matrices, with minimum-prevalence-norm selection among tied solutions\\
Propagation draws & Attempt all 4000 component draws; require more than
3000 successful corrections and summarize all successes\\
Empty matched-MLE prediction column & Uniform reverse-probability column\\
Label-shift MLE ties & Minimum-prevalence-norm selection among likelihood
maximizers\\
Joint Bayesian sampling & Four chains, each with 2000 warm-up iterations
and 4000 retained draws\\
Bayesian diagnostics & Valid finite prevalence draws; rank $\widehat R<1.01$
and bulk effective sample size $\geq400$ for every prevalence component\\
\bottomrule
\end{tabularx}
\end{table}

\subsection{Success rates}
\label{app:availability}
Exclusions are applied separately for each method and measure; an available point estimate
is retained even if its interval is unavailable. Finite ordered endpoints outside $[0,1]$ are evaluated without truncation or range-based rejection. If no complete interval set is available, coverage and width are undefined, rather than zero.

Across the 66 five-class settings (594,000 method--replication results), 7 have unavailable point estimates ($0.0012\%$) and 31 have unavailable interval sets ($0.0052\%$). The MLE accounts for three unavailable point estimates and 27 unavailable interval sets, GAC with posterior propagation for one of each, and the joint Bayesian procedures for the remaining three of each, all under label shift. At C6, the MLE has no point estimate in two replications with the weak classifier, and no interval set in these two and in one replication with the good classifier.
These counts exclude the $K=20$ simulation and the real-data applications. In the VA application under label shift, the joint Bayesian procedures met the diagnostics in Table~\ref{tab:simulation-audit} in 0 of 200 replications for either classifier, so their results are not reported (Appendix~\ref{app:va_shift}).

\subsection{Results across all settings}
\label{app:simulation-overview}
Tables~\ref{tab:sim-full-c1}--\ref{tab:sim-full-c6} and~\ref{tab:sim-balanced} report the nine procedures in all 66 five-class settings. Tables~\ref{tab:sim-full-c1}--\ref{tab:sim-full-c6} cover one configuration each: panels (A) and (B) contain the six main scenarios in Table~\ref{tab:sim_design}, and panel (C) the skewed-target scenarios. Table~\ref{tab:sim-balanced} reports the balanced target. Coverage and width are averaged over the replications with complete interval sets (Appendix~\ref{app:availability}).

With the balanced target (Table~\ref{tab:sim-balanced}), the good classifier preserves the uniform prevalence vector, so CC has a small error (0.022--0.072) despite imperfect individual classification; this does not extend to the skewed or imbalanced targets, or to the asymmetric classifier, whose errors do not cancel (CC error 0.129--0.156, coverage 48.5\%--62.9\%). With the asymmetric classifier at $m=100$, the shrinkage procedures also undercover (83.3\%--90.0\%), whereas the MLE and Bayesian quantification cover 93.5\%--96.0\%.

Comparing C1 with C4, C2 with C5, and C3 with C6 shows the effect of a smaller target sample: it raises the error of the procedures that correct through the confusion matrix (for the MLE under label shift with the good classifier, from 0.047 at C1 to 0.077 at C4), but much less when the calibration sample is small (from 0.138 at C3 to 0.146 at C6). Their coverage changes little, except that the shrinkage procedures at $m=100$ generally cover more often with $N=500$ than with $N=5000$ (for GAC with shrinkage under label shift with the good classifier, 89.0\% versus 85.3\%), possibly because wider intervals absorb more of the shrinkage bias. The comparison of the MLE and Bayesian quantification at $m=100$ (Table~\ref{tab:sim-m100}) also holds at C6: under label shift, Bayesian quantification has the smaller error with the good and asymmetric classifiers (0.110 versus 0.146 and 0.111 versus 0.235) but not with the weak classifier (0.674 versus 0.546).

\begin{table}[tbp]
\centering\footnotesize
\caption{Simulation results for configuration C1 ($N=5000$, $m=1000$). Entries are mean $\ell_1$ error, mean marginal coverage (\%), and mean marginal interval width. Scenarios are defined in Tables~\ref{tab:sim_design} and~\ref{tab:sensitivity-scenarios}.}
\label{tab:sim-full-c1}
\setlength{\tabcolsep}{2.5pt}
\begin{tabularx}{\linewidth}{@{}>{\raggedright\arraybackslash}X*{3}{>{\raggedleft\arraybackslash}p{2.9em}}@{\hspace{9pt}}*{3}{>{\raggedleft\arraybackslash}p{2.9em}}@{\hspace{9pt}}*{3}{>{\raggedleft\arraybackslash}p{2.9em}}@{}}
\toprule
& \multicolumn{3}{c}{Good classifier} & \multicolumn{3}{c}{Weak classifier} & \multicolumn{3}{c}{Asymmetric classifier}\\
\cmidrule(lr){2-4}\cmidrule(lr){5-7}\cmidrule(l){8-10}
Method & $\ell_1$ & Cov. & Width & $\ell_1$ & Cov. & Width & $\ell_1$ & Cov. & Width\\
\midrule
\multicolumn{10}{@{}l}{\textit{(A) Matched prevalence, imbalanced target}}\\
CC & 0.226 & 0.0 & 0.017 & 0.824 & 0.0 & 0.022 & 0.197 & 0.0 & 0.017 \\
Calibration proportions & 0.032 & 95.8 & 0.032 & 0.032 & 95.4 & 0.032 & 0.032 & 95.3 & 0.032 \\
PPI & 0.033 & 95.4 & 0.033 & 0.057 & 95.0 & 0.055 & 0.039 & 95.0 & 0.038 \\
GAC & 0.041 & 95.5 & 0.042 & 0.163 & 97.0 & 0.150 & 0.097 & 97.3 & 0.084 \\
GAC with shrinkage & 0.037 & 95.3 & 0.037 & 0.113 & 95.3 & 0.104 & 0.056 & 94.6 & 0.054 \\
MLE & 0.025 & 95.0 & 0.025 & 0.031 & 94.1 & 0.030 & 0.028 & 94.5 & 0.027 \\
Bayesian quantification & 0.025 & 95.7 & 0.025 & 0.032 & 94.3 & 0.030 & 0.028 & 95.1 & 0.027 \\
Bayesian quantification with shrinkage & 0.024 & 94.9 & 0.024 & 0.032 & 93.8 & 0.030 & 0.027 & 94.2 & 0.026 \\
GAC with posterior propagation & 0.044 & 96.2 & 0.046 & 0.142 & 97.1 & 0.154 & 0.073 & 97.7 & 0.086 \\
\midrule
\multicolumn{10}{@{}l}{\textit{(B) Label shift}}\\
CC & 0.226 & 0.0 & 0.017 & 0.824 & 0.0 & 0.022 & 0.197 & 0.0 & 0.017 \\
Calibration proportions & 0.600 & 1.8 & 0.045 & 0.598 & 2.1 & 0.045 & 0.600 & 2.0 & 0.045 \\
PPI & 0.116 & 45.3 & 0.034 & 0.411 & 19.9 & 0.060 & 0.167 & 42.0 & 0.045 \\
GAC & 0.047 & 94.1 & 0.045 & 0.171 & 95.7 & 0.146 & 0.095 & 96.5 & 0.081 \\
GAC with shrinkage & 0.044 & 93.9 & 0.043 & 0.149 & 94.0 & 0.125 & 0.069 & 95.1 & 0.064 \\
MLE & 0.047 & 94.1 & 0.045 & 0.170 & 95.9 & 0.150 & 0.096 & 96.4 & 0.082 \\
Bayesian quantification & 0.047 & 95.0 & 0.047 & 0.131 & 97.9 & 0.143 & 0.063 & 97.6 & 0.077 \\
Bayesian quantification with shrinkage & 0.044 & 94.1 & 0.043 & 0.136 & 94.3 & 0.122 & 0.061 & 96.4 & 0.064 \\
GAC with posterior propagation & 0.048 & 94.7 & 0.048 & 0.148 & 95.8 & 0.147 & 0.076 & 96.9 & 0.082 \\
\midrule
\multicolumn{10}{@{}l}{\textit{(C) Matched prevalence, skewed target}}\\
CC & 0.116 & 30.5 & 0.021 & 0.416 & 18.9 & 0.022 & 0.053 & 58.0 & 0.020 \\
Calibration proportions & 0.045 & 95.0 & 0.045 & 0.045 & 95.0 & 0.045 & 0.045 & 95.2 & 0.045 \\
PPI & 0.037 & 94.8 & 0.036 & 0.061 & 94.8 & 0.060 & 0.048 & 95.1 & 0.047 \\
GAC & 0.045 & 94.7 & 0.044 & 0.172 & 96.3 & 0.179 & 0.134 & 97.1 & 0.122 \\
GAC with shrinkage & 0.042 & 94.6 & 0.041 & 0.127 & 95.4 & 0.128 & 0.080 & 94.9 & 0.079 \\
MLE & 0.032 & 94.7 & 0.031 & 0.044 & 94.0 & 0.042 & 0.038 & 95.2 & 0.037 \\
Bayesian quantification & 0.031 & 95.4 & 0.031 & 0.043 & 94.5 & 0.042 & 0.038 & 95.4 & 0.037 \\
Bayesian quantification with shrinkage & 0.031 & 94.5 & 0.030 & 0.043 & 93.9 & 0.041 & 0.037 & 94.9 & 0.036 \\
GAC with posterior propagation & 0.046 & 95.8 & 0.047 & 0.170 & 96.5 & 0.183 & 0.106 & 97.3 & 0.124 \\
\bottomrule
\end{tabularx}
\end{table}

\begin{table}[tbp]
\centering\footnotesize
\caption{Simulation results for configuration C2 ($N=5000$, $m=500$). Entries are mean $\ell_1$ error, mean marginal coverage (\%), and mean marginal interval width. Scenarios are defined in Tables~\ref{tab:sim_design} and~\ref{tab:sensitivity-scenarios}.}
\label{tab:sim-full-c2}
\setlength{\tabcolsep}{2.5pt}
\begin{tabularx}{\linewidth}{@{}>{\raggedright\arraybackslash}X*{3}{>{\raggedleft\arraybackslash}p{2.9em}}@{\hspace{9pt}}*{3}{>{\raggedleft\arraybackslash}p{2.9em}}@{\hspace{9pt}}*{3}{>{\raggedleft\arraybackslash}p{2.9em}}@{}}
\toprule
& \multicolumn{3}{c}{Good classifier} & \multicolumn{3}{c}{Weak classifier} & \multicolumn{3}{c}{Asymmetric classifier}\\
\cmidrule(lr){2-4}\cmidrule(lr){5-7}\cmidrule(l){8-10}
Method & $\ell_1$ & Cov. & Width & $\ell_1$ & Cov. & Width & $\ell_1$ & Cov. & Width\\
\midrule
\multicolumn{10}{@{}l}{\textit{(A) Matched prevalence, imbalanced target}}\\
CC & 0.226 & 0.0 & 0.017 & 0.824 & 0.0 & 0.022 & 0.196 & 0.1 & 0.017 \\
Calibration proportions & 0.044 & 96.4 & 0.046 & 0.044 & 96.0 & 0.046 & 0.044 & 95.8 & 0.046 \\
PPI & 0.045 & 94.0 & 0.044 & 0.077 & 94.7 & 0.072 & 0.052 & 94.5 & 0.051 \\
GAC & 0.056 & 94.2 & 0.057 & 0.209 & 97.9 & 0.202 & 0.115 & 97.6 & 0.105 \\
GAC with shrinkage & 0.047 & 94.0 & 0.046 & 0.131 & 93.6 & 0.114 & 0.060 & 94.3 & 0.059 \\
MLE & 0.034 & 94.5 & 0.034 & 0.043 & 94.7 & 0.043 & 0.039 & 94.5 & 0.038 \\
Bayesian quantification & 0.034 & 96.0 & 0.035 & 0.044 & 94.9 & 0.043 & 0.038 & 95.6 & 0.038 \\
Bayesian quantification with shrinkage & 0.033 & 94.1 & 0.031 & 0.045 & 93.8 & 0.042 & 0.035 & 93.5 & 0.034 \\
GAC with posterior propagation & 0.062 & 96.5 & 0.067 & 0.167 & 98.3 & 0.209 & 0.084 & 98.1 & 0.108 \\
\midrule
\multicolumn{10}{@{}l}{\textit{(B) Label shift}}\\
CC & 0.226 & 0.0 & 0.017 & 0.824 & 0.0 & 0.022 & 0.196 & 0.1 & 0.017 \\
Calibration proportions & 0.599 & 8.2 & 0.064 & 0.599 & 7.8 & 0.064 & 0.600 & 7.9 & 0.064 \\
PPI & 0.121 & 57.2 & 0.045 & 0.417 & 28.7 & 0.081 & 0.174 & 55.2 & 0.061 \\
GAC & 0.062 & 93.4 & 0.060 & 0.214 & 96.5 & 0.186 & 0.117 & 96.6 & 0.099 \\
GAC with shrinkage & 0.057 & 92.7 & 0.053 & 0.190 & 90.8 & 0.141 & 0.079 & 93.7 & 0.072 \\
MLE & 0.062 & 93.4 & 0.059 & 0.219 & 97.0 & 0.232 & 0.119 & 96.5 & 0.101 \\
Bayesian quantification & 0.060 & 95.8 & 0.063 & 0.190 & 97.0 & 0.191 & 0.073 & 98.2 & 0.093 \\
Bayesian quantification with shrinkage & 0.055 & 93.5 & 0.053 & 0.189 & 90.2 & 0.138 & 0.069 & 95.3 & 0.071 \\
GAC with posterior propagation & 0.066 & 95.1 & 0.065 & 0.174 & 96.6 & 0.187 & 0.091 & 97.2 & 0.100 \\
\midrule
\multicolumn{10}{@{}l}{\textit{(C) Matched prevalence, skewed target}}\\
CC & 0.117 & 30.3 & 0.021 & 0.416 & 19.0 & 0.022 & 0.054 & 57.7 & 0.020 \\
Calibration proportions & 0.062 & 96.1 & 0.064 & 0.063 & 95.7 & 0.064 & 0.063 & 96.0 & 0.064 \\
PPI & 0.048 & 94.2 & 0.047 & 0.085 & 94.0 & 0.081 & 0.065 & 94.6 & 0.063 \\
GAC & 0.058 & 94.5 & 0.059 & 0.240 & 96.6 & 0.253 & 0.169 & 97.1 & 0.156 \\
GAC with shrinkage & 0.049 & 94.2 & 0.049 & 0.145 & 94.6 & 0.143 & 0.087 & 94.3 & 0.085 \\
MLE & 0.042 & 94.4 & 0.041 & 0.062 & 94.3 & 0.059 & 0.053 & 94.5 & 0.052 \\
Bayesian quantification & 0.041 & 95.8 & 0.043 & 0.061 & 94.7 & 0.059 & 0.052 & 95.3 & 0.052 \\
Bayesian quantification with shrinkage & 0.039 & 94.1 & 0.038 & 0.061 & 93.7 & 0.057 & 0.050 & 93.4 & 0.047 \\
GAC with posterior propagation & 0.061 & 96.3 & 0.067 & 0.222 & 97.0 & 0.259 & 0.128 & 97.5 & 0.159 \\
\bottomrule
\end{tabularx}
\end{table}

\begin{table}[tbp]
\centering\footnotesize
\caption{Simulation results for configuration C3 ($N=5000$, $m=100$). Entries are mean $\ell_1$ error, mean marginal coverage (\%), and mean marginal interval width. Scenarios are defined in Tables~\ref{tab:sim_design} and~\ref{tab:sensitivity-scenarios}. Panels (A) and (B) repeat Table~\ref{tab:sim-m100}.}
\label{tab:sim-full-c3}
\setlength{\tabcolsep}{2.5pt}
\begin{tabularx}{\linewidth}{@{}>{\raggedright\arraybackslash}X*{3}{>{\raggedleft\arraybackslash}p{2.9em}}@{\hspace{9pt}}*{3}{>{\raggedleft\arraybackslash}p{2.9em}}@{\hspace{9pt}}*{3}{>{\raggedleft\arraybackslash}p{2.9em}}@{}}
\toprule
& \multicolumn{3}{c}{Good classifier} & \multicolumn{3}{c}{Weak classifier} & \multicolumn{3}{c}{Asymmetric classifier}\\
\cmidrule(lr){2-4}\cmidrule(lr){5-7}\cmidrule(l){8-10}
Method & $\ell_1$ & Cov. & Width & $\ell_1$ & Cov. & Width & $\ell_1$ & Cov. & Width\\
\midrule
\multicolumn{10}{@{}l}{\textit{(A) Matched prevalence, imbalanced target}}\\
CC & 0.225 & 0.0 & 0.017 & 0.825 & 0.0 & 0.022 & 0.196 & 0.0 & 0.017 \\
Calibration proportions & 0.098 & 97.9 & 0.107 & 0.098 & 97.3 & 0.107 & 0.097 & 97.6 & 0.107 \\
PPI & 0.092 & 93.2 & 0.080 & 0.151 & 94.7 & 0.128 & 0.108 & 94.0 & 0.095 \\
GAC & 0.130 & 97.0 & 0.155 & 0.359 & 99.2 & 0.399 & 0.202 & 98.7 & 0.234 \\
GAC with shrinkage & 0.080 & 90.1 & 0.068 & 0.255 & 76.1 & 0.134 & 0.080 & 92.0 & 0.072 \\
MLE & 0.079 & 92.3 & 0.074 & 0.100 & 92.0 & 0.094 & 0.091 & 92.2 & 0.084 \\
Bayesian quantification & 0.071 & 97.5 & 0.078 & 0.104 & 94.5 & 0.097 & 0.074 & 96.9 & 0.079 \\
Bayesian quantification with shrinkage & 0.068 & 90.1 & 0.055 & 0.125 & 88.2 & 0.090 & 0.064 & 91.9 & 0.056 \\
GAC with posterior propagation & 0.108 & 99.0 & 0.163 & 0.307 & 99.2 & 0.466 & 0.115 & 99.1 & 0.184 \\
\midrule
\multicolumn{10}{@{}l}{\textit{(B) Label shift}}\\
CC & 0.225 & 0.0 & 0.017 & 0.825 & 0.0 & 0.022 & 0.196 & 0.0 & 0.017 \\
Calibration proportions & 0.601 & 27.0 & 0.147 & 0.600 & 27.8 & 0.147 & 0.602 & 28.0 & 0.147 \\
PPI & 0.144 & 79.4 & 0.086 & 0.434 & 61.0 & 0.161 & 0.204 & 78.5 & 0.117 \\
GAC & 0.129 & 92.3 & 0.116 & 0.378 & 97.8 & 0.396 & 0.198 & 97.5 & 0.190 \\
GAC with shrinkage & 0.094 & 85.3 & 0.072 & 0.379 & 62.7 & 0.151 & 0.101 & 87.6 & 0.081 \\
MLE & 0.138 & 89.9 & 0.159 & 0.514 & 96.9 & 0.550 & 0.219 & 96.8 & 0.266 \\
Bayesian quantification & 0.091 & 99.7 & 0.129 & 0.631 & 86.7 & 0.432 & 0.095 & 99.7 & 0.157 \\
Bayesian quantification with shrinkage & 0.089 & 86.4 & 0.072 & 0.393 & 65.7 & 0.157 & 0.090 & 91.9 & 0.081 \\
GAC with posterior propagation & 0.132 & 95.5 & 0.127 & 0.348 & 98.7 & 0.446 & 0.144 & 97.1 & 0.156 \\
\midrule
\multicolumn{10}{@{}l}{\textit{(C) Matched prevalence, skewed target}}\\
CC & 0.117 & 30.7 & 0.021 & 0.417 & 19.1 & 0.022 & 0.054 & 57.9 & 0.020 \\
Calibration proportions & 0.140 & 97.0 & 0.147 & 0.139 & 96.8 & 0.147 & 0.141 & 96.9 & 0.147 \\
PPI & 0.098 & 92.8 & 0.091 & 0.176 & 95.1 & 0.166 & 0.134 & 94.2 & 0.129 \\
GAC & 0.130 & 94.3 & 0.154 & 0.474 & 99.4 & 0.453 & 0.289 & 98.6 & 0.286 \\
GAC with shrinkage & 0.069 & 91.0 & 0.064 & 0.192 & 84.8 & 0.140 & 0.091 & 93.1 & 0.087 \\
MLE & 0.091 & 92.9 & 0.087 & 0.137 & 93.8 & 0.133 & 0.118 & 94.1 & 0.114 \\
Bayesian quantification & 0.082 & 98.3 & 0.101 & 0.129 & 95.5 & 0.128 & 0.105 & 96.5 & 0.111 \\
Bayesian quantification with shrinkage & 0.064 & 93.6 & 0.062 & 0.132 & 89.0 & 0.104 & 0.079 & 93.3 & 0.073 \\
GAC with posterior propagation & 0.138 & 99.2 & 0.207 & 0.296 & 99.7 & 0.490 & 0.192 & 99.6 & 0.299 \\
\bottomrule
\end{tabularx}
\end{table}

\begin{table}[tbp]
\centering\footnotesize
\caption{Simulation results for configuration C4 ($N=500$, $m=1000$). Entries are mean $\ell_1$ error, mean marginal coverage (\%), and mean marginal interval width. Scenarios are defined in Tables~\ref{tab:sim_design} and~\ref{tab:sensitivity-scenarios}.}
\label{tab:sim-full-c4}
\setlength{\tabcolsep}{2.5pt}
\begin{tabularx}{\linewidth}{@{}>{\raggedright\arraybackslash}X*{3}{>{\raggedleft\arraybackslash}p{2.9em}}@{\hspace{9pt}}*{3}{>{\raggedleft\arraybackslash}p{2.9em}}@{\hspace{9pt}}*{3}{>{\raggedleft\arraybackslash}p{2.9em}}@{}}
\toprule
& \multicolumn{3}{c}{Good classifier} & \multicolumn{3}{c}{Weak classifier} & \multicolumn{3}{c}{Asymmetric classifier}\\
\cmidrule(lr){2-4}\cmidrule(lr){5-7}\cmidrule(l){8-10}
Method & $\ell_1$ & Cov. & Width & $\ell_1$ & Cov. & Width & $\ell_1$ & Cov. & Width\\
\midrule
\multicolumn{10}{@{}l}{\textit{(A) Matched prevalence, imbalanced target}}\\
CC & 0.224 & 22.6 & 0.055 & 0.826 & 0.0 & 0.069 & 0.196 & 33.0 & 0.054 \\
Calibration proportions & 0.031 & 96.1 & 0.032 & 0.031 & 96.4 & 0.032 & 0.031 & 96.1 & 0.032 \\
PPI & 0.061 & 95.1 & 0.060 & 0.085 & 94.9 & 0.079 & 0.063 & 95.2 & 0.062 \\
GAC & 0.076 & 95.2 & 0.074 & 0.232 & 96.3 & 0.203 & 0.133 & 96.9 & 0.114 \\
GAC with shrinkage & 0.072 & 95.1 & 0.070 & 0.176 & 95.2 & 0.152 & 0.097 & 94.6 & 0.089 \\
MLE & 0.029 & 95.2 & 0.029 & 0.031 & 95.5 & 0.031 & 0.030 & 95.1 & 0.030 \\
Bayesian quantification & 0.029 & 95.5 & 0.029 & 0.031 & 95.8 & 0.031 & 0.030 & 95.3 & 0.030 \\
Bayesian quantification with shrinkage & 0.029 & 95.2 & 0.028 & 0.031 & 95.5 & 0.031 & 0.030 & 95.1 & 0.029 \\
GAC with posterior propagation & 0.079 & 95.8 & 0.080 & 0.202 & 96.4 & 0.212 & 0.107 & 97.1 & 0.120 \\
\midrule
\multicolumn{10}{@{}l}{\textit{(B) Label shift}}\\
CC & 0.224 & 22.6 & 0.055 & 0.826 & 0.0 & 0.069 & 0.196 & 33.0 & 0.054 \\
Calibration proportions & 0.599 & 2.0 & 0.045 & 0.600 & 1.7 & 0.045 & 0.599 & 2.0 & 0.045 \\
PPI & 0.122 & 72.0 & 0.061 & 0.419 & 30.2 & 0.086 & 0.171 & 58.5 & 0.066 \\
GAC & 0.077 & 95.6 & 0.075 & 0.234 & 95.5 & 0.193 & 0.134 & 96.2 & 0.111 \\
GAC with shrinkage & 0.075 & 95.4 & 0.073 & 0.213 & 94.5 & 0.172 & 0.111 & 94.8 & 0.098 \\
MLE & 0.077 & 95.5 & 0.075 & 0.235 & 95.7 & 0.200 & 0.134 & 96.4 & 0.112 \\
Bayesian quantification & 0.073 & 96.8 & 0.077 & 0.206 & 96.4 & 0.195 & 0.086 & 98.2 & 0.107 \\
Bayesian quantification with shrinkage & 0.072 & 96.1 & 0.073 & 0.202 & 93.5 & 0.169 & 0.087 & 97.5 & 0.097 \\
GAC with posterior propagation & 0.077 & 96.0 & 0.078 & 0.201 & 95.9 & 0.197 & 0.108 & 96.7 & 0.115 \\
\midrule
\multicolumn{10}{@{}l}{\textit{(C) Matched prevalence, skewed target}}\\
CC & 0.135 & 64.0 & 0.067 & 0.428 & 28.3 & 0.071 & 0.082 & 86.5 & 0.065 \\
Calibration proportions & 0.044 & 96.0 & 0.045 & 0.045 & 95.4 & 0.045 & 0.045 & 95.2 & 0.045 \\
PPI & 0.072 & 95.4 & 0.071 & 0.090 & 95.0 & 0.088 & 0.078 & 95.1 & 0.076 \\
GAC & 0.088 & 95.1 & 0.088 & 0.271 & 95.7 & 0.258 & 0.195 & 96.3 & 0.171 \\
GAC with shrinkage & 0.086 & 95.0 & 0.085 & 0.215 & 95.4 & 0.204 & 0.141 & 95.1 & 0.134 \\
MLE & 0.040 & 95.3 & 0.039 & 0.044 & 95.0 & 0.043 & 0.043 & 94.2 & 0.041 \\
Bayesian quantification & 0.040 & 95.8 & 0.039 & 0.044 & 95.1 & 0.043 & 0.042 & 94.7 & 0.041 \\
Bayesian quantification with shrinkage & 0.040 & 95.5 & 0.039 & 0.044 & 94.9 & 0.043 & 0.042 & 94.5 & 0.041 \\
GAC with posterior propagation & 0.091 & 95.6 & 0.092 & 0.260 & 96.1 & 0.264 & 0.162 & 97.0 & 0.175 \\
\bottomrule
\end{tabularx}
\end{table}

\begin{table}[tbp]
\centering\footnotesize
\caption{Simulation results for configuration C5 ($N=500$, $m=500$). Entries are mean $\ell_1$ error, mean marginal coverage (\%), and mean marginal interval width. Scenarios are defined in Tables~\ref{tab:sim_design} and~\ref{tab:sensitivity-scenarios}.}
\label{tab:sim-full-c5}
\setlength{\tabcolsep}{2.5pt}
\begin{tabularx}{\linewidth}{@{}>{\raggedright\arraybackslash}X*{3}{>{\raggedleft\arraybackslash}p{2.9em}}@{\hspace{9pt}}*{3}{>{\raggedleft\arraybackslash}p{2.9em}}@{\hspace{9pt}}*{3}{>{\raggedleft\arraybackslash}p{2.9em}}@{}}
\toprule
& \multicolumn{3}{c}{Good classifier} & \multicolumn{3}{c}{Weak classifier} & \multicolumn{3}{c}{Asymmetric classifier}\\
\cmidrule(lr){2-4}\cmidrule(lr){5-7}\cmidrule(l){8-10}
Method & $\ell_1$ & Cov. & Width & $\ell_1$ & Cov. & Width & $\ell_1$ & Cov. & Width\\
\midrule
\multicolumn{10}{@{}l}{\textit{(A) Matched prevalence, imbalanced target}}\\
CC & 0.226 & 22.7 & 0.056 & 0.825 & 0.0 & 0.069 & 0.197 & 31.7 & 0.054 \\
Calibration proportions & 0.045 & 96.4 & 0.046 & 0.045 & 95.7 & 0.046 & 0.044 & 95.6 & 0.046 \\
PPI & 0.069 & 95.0 & 0.066 & 0.099 & 94.5 & 0.090 & 0.073 & 94.8 & 0.070 \\
GAC & 0.085 & 95.0 & 0.083 & 0.258 & 97.7 & 0.248 & 0.148 & 97.4 & 0.127 \\
GAC with shrinkage & 0.078 & 95.0 & 0.074 & 0.177 & 94.3 & 0.150 & 0.093 & 94.5 & 0.087 \\
MLE & 0.040 & 94.3 & 0.039 & 0.045 & 94.4 & 0.043 & 0.042 & 94.4 & 0.041 \\
Bayesian quantification & 0.040 & 95.4 & 0.039 & 0.045 & 94.3 & 0.044 & 0.041 & 94.8 & 0.041 \\
Bayesian quantification with shrinkage & 0.040 & 94.3 & 0.038 & 0.046 & 94.0 & 0.043 & 0.040 & 94.1 & 0.039 \\
GAC with posterior propagation & 0.093 & 96.2 & 0.096 & 0.216 & 97.7 & 0.261 & 0.113 & 97.8 & 0.135 \\
\midrule
\multicolumn{10}{@{}l}{\textit{(B) Label shift}}\\
CC & 0.226 & 22.7 & 0.056 & 0.825 & 0.0 & 0.069 & 0.197 & 31.7 & 0.054 \\
Calibration proportions & 0.598 & 7.9 & 0.064 & 0.602 & 8.0 & 0.064 & 0.599 & 7.7 & 0.064 \\
PPI & 0.128 & 75.6 & 0.067 & 0.423 & 37.8 & 0.101 & 0.177 & 65.7 & 0.077 \\
GAC & 0.088 & 95.0 & 0.083 & 0.264 & 96.3 & 0.224 & 0.146 & 97.0 & 0.123 \\
GAC with shrinkage & 0.083 & 94.6 & 0.079 & 0.238 & 92.5 & 0.178 & 0.110 & 95.1 & 0.099 \\
MLE & 0.088 & 94.9 & 0.083 & 0.270 & 96.5 & 0.275 & 0.147 & 97.0 & 0.125 \\
Bayesian quantification & 0.082 & 96.7 & 0.087 & 0.265 & 95.3 & 0.237 & 0.091 & 98.4 & 0.118 \\
Bayesian quantification with shrinkage & 0.080 & 95.2 & 0.078 & 0.244 & 89.9 & 0.175 & 0.091 & 96.8 & 0.098 \\
GAC with posterior propagation & 0.090 & 95.7 & 0.089 & 0.221 & 96.3 & 0.229 & 0.114 & 97.2 & 0.127 \\
\midrule
\multicolumn{10}{@{}l}{\textit{(C) Matched prevalence, skewed target}}\\
CC & 0.132 & 64.8 & 0.067 & 0.426 & 29.0 & 0.071 & 0.081 & 87.0 & 0.065 \\
Calibration proportions & 0.063 & 96.2 & 0.064 & 0.064 & 95.9 & 0.064 & 0.062 & 95.8 & 0.064 \\
PPI & 0.078 & 95.7 & 0.077 & 0.107 & 94.7 & 0.103 & 0.089 & 95.1 & 0.087 \\
GAC & 0.096 & 95.2 & 0.096 & 0.318 & 96.7 & 0.308 & 0.217 & 97.3 & 0.193 \\
GAC with shrinkage & 0.089 & 95.1 & 0.088 & 0.210 & 95.1 & 0.202 & 0.136 & 94.7 & 0.130 \\
MLE & 0.052 & 95.0 & 0.052 & 0.063 & 94.7 & 0.061 & 0.057 & 94.3 & 0.057 \\
Bayesian quantification & 0.051 & 95.7 & 0.052 & 0.063 & 94.9 & 0.060 & 0.057 & 94.8 & 0.056 \\
Bayesian quantification with shrinkage & 0.051 & 94.9 & 0.050 & 0.063 & 94.3 & 0.059 & 0.056 & 94.0 & 0.054 \\
GAC with posterior propagation & 0.101 & 96.1 & 0.105 & 0.290 & 97.3 & 0.319 & 0.173 & 97.6 & 0.200 \\
\bottomrule
\end{tabularx}
\end{table}

\begin{table}[tbp]
\centering\footnotesize
\caption{Simulation results for configuration C6 ($N=500$, $m=100$). Entries are mean $\ell_1$ error, mean marginal coverage (\%), and mean marginal interval width. Scenarios are defined in Tables~\ref{tab:sim_design} and~\ref{tab:sensitivity-scenarios}.}
\label{tab:sim-full-c6}
\setlength{\tabcolsep}{2.5pt}
\begin{tabularx}{\linewidth}{@{}>{\raggedright\arraybackslash}X*{3}{>{\raggedleft\arraybackslash}p{2.9em}}@{\hspace{9pt}}*{3}{>{\raggedleft\arraybackslash}p{2.9em}}@{\hspace{9pt}}*{3}{>{\raggedleft\arraybackslash}p{2.9em}}@{}}
\toprule
& \multicolumn{3}{c}{Good classifier} & \multicolumn{3}{c}{Weak classifier} & \multicolumn{3}{c}{Asymmetric classifier}\\
\cmidrule(lr){2-4}\cmidrule(lr){5-7}\cmidrule(l){8-10}
Method & $\ell_1$ & Cov. & Width & $\ell_1$ & Cov. & Width & $\ell_1$ & Cov. & Width\\
\midrule
\multicolumn{10}{@{}l}{\textit{(A) Matched prevalence, imbalanced target}}\\
CC & 0.225 & 22.5 & 0.056 & 0.824 & 0.0 & 0.069 & 0.196 & 33.4 & 0.054 \\
Calibration proportions & 0.101 & 96.9 & 0.107 & 0.100 & 97.7 & 0.107 & 0.099 & 97.2 & 0.107 \\
PPI & 0.104 & 93.5 & 0.092 & 0.162 & 94.1 & 0.134 & 0.119 & 94.0 & 0.104 \\
GAC & 0.148 & 96.3 & 0.164 & 0.370 & 99.3 & 0.409 & 0.220 & 98.4 & 0.245 \\
GAC with shrinkage & 0.099 & 92.2 & 0.087 & 0.268 & 82.3 & 0.156 & 0.099 & 94.0 & 0.090 \\
MLE & 0.085 & 92.6 & 0.078 & 0.101 & 91.4 & 0.094 & 0.093 & 92.0 & 0.085 \\
Bayesian quantification & 0.080 & 96.3 & 0.082 & 0.104 & 94.7 & 0.097 & 0.080 & 96.4 & 0.083 \\
Bayesian quantification with shrinkage & 0.077 & 91.3 & 0.065 & 0.120 & 89.4 & 0.092 & 0.073 & 93.1 & 0.066 \\
GAC with posterior propagation & 0.127 & 98.8 & 0.180 & 0.331 & 99.2 & 0.488 & 0.124 & 99.3 & 0.202 \\
\midrule
\multicolumn{10}{@{}l}{\textit{(B) Label shift}}\\
CC & 0.225 & 22.5 & 0.056 & 0.824 & 0.0 & 0.069 & 0.196 & 33.4 & 0.054 \\
Calibration proportions & 0.602 & 27.8 & 0.147 & 0.603 & 26.9 & 0.147 & 0.603 & 27.6 & 0.147 \\
PPI & 0.152 & 83.6 & 0.099 & 0.442 & 62.8 & 0.170 & 0.206 & 82.5 & 0.125 \\
GAC & 0.143 & 93.4 & 0.130 & 0.414 & 97.6 & 0.416 & 0.212 & 97.9 & 0.204 \\
GAC with shrinkage & 0.111 & 89.0 & 0.091 & 0.390 & 69.8 & 0.176 & 0.116 & 92.1 & 0.100 \\
MLE & 0.146 & 91.6 & 0.174 & 0.546 & 96.8 & 0.576 & 0.235 & 97.4 & 0.285 \\
Bayesian quantification & 0.110 & 99.3 & 0.144 & 0.674 & 86.4 & 0.449 & 0.111 & 99.4 & 0.173 \\
Bayesian quantification with shrinkage & 0.109 & 89.7 & 0.090 & 0.416 & 69.1 & 0.178 & 0.105 & 93.8 & 0.099 \\
GAC with posterior propagation & 0.142 & 96.2 & 0.142 & 0.377 & 98.6 & 0.471 & 0.149 & 96.8 & 0.172 \\
\midrule
\multicolumn{10}{@{}l}{\textit{(C) Matched prevalence, skewed target}}\\
CC & 0.133 & 64.8 & 0.067 & 0.427 & 28.3 & 0.071 & 0.082 & 87.0 & 0.065 \\
Calibration proportions & 0.144 & 96.3 & 0.147 & 0.141 & 96.1 & 0.147 & 0.142 & 96.6 & 0.147 \\
PPI & 0.115 & 94.2 & 0.111 & 0.193 & 94.6 & 0.175 & 0.150 & 94.4 & 0.142 \\
GAC & 0.150 & 95.2 & 0.173 & 0.520 & 99.1 & 0.469 & 0.322 & 98.2 & 0.304 \\
GAC with shrinkage & 0.098 & 94.0 & 0.096 & 0.224 & 87.5 & 0.174 & 0.122 & 94.2 & 0.118 \\
MLE & 0.102 & 93.1 & 0.097 & 0.140 & 93.0 & 0.134 & 0.124 & 93.2 & 0.118 \\
Bayesian quantification & 0.096 & 97.3 & 0.107 & 0.134 & 94.7 & 0.129 & 0.112 & 96.1 & 0.116 \\
Bayesian quantification with shrinkage & 0.083 & 94.2 & 0.080 & 0.137 & 89.9 & 0.112 & 0.094 & 93.5 & 0.088 \\
GAC with posterior propagation & 0.163 & 98.9 & 0.228 & 0.331 & 99.6 & 0.510 & 0.219 & 99.3 & 0.322 \\
\bottomrule
\end{tabularx}
\end{table}

\begin{table}[tbp]
\centering\footnotesize
\caption{Simulation results for the balanced target under matched prevalence with the good and asymmetric classifiers. Entries are mean $\ell_1$ error, mean marginal coverage (\%), and mean marginal interval width. With $N=5000$, the three column groups are configurations C1--C3; with $N=500$, they are C4--C6.}
\label{tab:sim-balanced}
\setlength{\tabcolsep}{3pt}
\begin{tabularx}{\linewidth}{@{}>{\raggedright\arraybackslash}Xrrr@{\hspace{12pt}}rrr@{\hspace{12pt}}rrr@{}}
\toprule
& \multicolumn{3}{c}{$m=1000$} & \multicolumn{3}{c}{$m=500$} & \multicolumn{3}{c}{$m=100$}\\
\cmidrule(lr){2-4}\cmidrule(lr){5-7}\cmidrule(l){8-10}
Method & $\ell_1$ & Cov. & Width & $\ell_1$ & Cov. & Width & $\ell_1$ & Cov. & Width\\
\midrule
\multicolumn{10}{@{}l}{\textit{(A) Good classifier, $N=5000$}}\\
CC & 0.023 & 95.1 & 0.022 & 0.023 & 95.5 & 0.022 & 0.022 & 95.2 & 0.022 \\
Calibration proportions & 0.051 & 95.0 & 0.051 & 0.071 & 95.6 & 0.072 & 0.159 & 96.9 & 0.164 \\
PPI & 0.038 & 94.5 & 0.037 & 0.050 & 94.1 & 0.048 & 0.100 & 92.5 & 0.096 \\
GAC & 0.046 & 94.8 & 0.045 & 0.060 & 94.6 & 0.059 & 0.126 & 93.0 & 0.145 \\
GAC with shrinkage & 0.043 & 94.8 & 0.042 & 0.051 & 94.6 & 0.050 & 0.059 & 93.7 & 0.060 \\
MLE & 0.034 & 94.6 & 0.033 & 0.046 & 93.9 & 0.044 & 0.097 & 92.2 & 0.092 \\
Bayesian quantification & 0.034 & 95.7 & 0.034 & 0.045 & 95.4 & 0.047 & 0.090 & 98.9 & 0.113 \\
Bayesian quantification with shrinkage & 0.033 & 95.0 & 0.032 & 0.042 & 93.9 & 0.041 & 0.059 & 95.7 & 0.063 \\
GAC with posterior propagation & 0.047 & 95.7 & 0.048 & 0.061 & 96.4 & 0.065 & 0.142 & 99.5 & 0.213 \\
\midrule
\multicolumn{10}{@{}l}{\textit{(B) Good classifier, $N=500$}}\\
CC & 0.072 & 95.8 & 0.072 & 0.072 & 95.5 & 0.072 & 0.071 & 95.8 & 0.072 \\
Calibration proportions & 0.050 & 95.3 & 0.051 & 0.071 & 95.4 & 0.072 & 0.163 & 95.9 & 0.164 \\
PPI & 0.077 & 94.9 & 0.076 & 0.085 & 95.0 & 0.082 & 0.121 & 94.5 & 0.117 \\
GAC & 0.095 & 94.7 & 0.094 & 0.103 & 95.0 & 0.102 & 0.154 & 94.4 & 0.172 \\
GAC with shrinkage & 0.092 & 94.7 & 0.091 & 0.096 & 94.6 & 0.094 & 0.098 & 94.8 & 0.097 \\
MLE & 0.044 & 95.2 & 0.044 & 0.058 & 94.9 & 0.057 & 0.108 & 93.7 & 0.105 \\
Bayesian quantification & 0.044 & 95.3 & 0.044 & 0.058 & 95.6 & 0.058 & 0.103 & 97.5 & 0.121 \\
Bayesian quantification with shrinkage & 0.044 & 95.2 & 0.043 & 0.057 & 94.9 & 0.056 & 0.084 & 94.8 & 0.085 \\
GAC with posterior propagation & 0.096 & 95.0 & 0.096 & 0.106 & 95.8 & 0.108 & 0.181 & 98.5 & 0.241 \\
\midrule
\multicolumn{10}{@{}l}{\textit{(C) Asymmetric classifier, $N=5000$}}\\
CC & 0.130 & 48.5 & 0.022 & 0.131 & 48.5 & 0.022 & 0.129 & 49.5 & 0.022 \\
Calibration proportions & 0.050 & 95.3 & 0.051 & 0.070 & 96.0 & 0.072 & 0.158 & 97.0 & 0.164 \\
PPI & 0.056 & 94.5 & 0.055 & 0.075 & 94.7 & 0.074 & 0.165 & 93.9 & 0.158 \\
GAC & 0.181 & 95.1 & 0.181 & 0.238 & 96.8 & 0.235 & 0.450 & 98.6 & 0.387 \\
GAC with shrinkage & 0.126 & 93.8 & 0.124 & 0.130 & 93.3 & 0.131 & 0.147 & 83.3 & 0.110 \\
MLE & 0.044 & 94.9 & 0.044 & 0.062 & 94.9 & 0.061 & 0.141 & 94.1 & 0.135 \\
Bayesian quantification & 0.044 & 95.0 & 0.044 & 0.061 & 95.5 & 0.061 & 0.131 & 96.0 & 0.134 \\
Bayesian quantification with shrinkage & 0.044 & 94.3 & 0.042 & 0.061 & 93.4 & 0.057 & 0.119 & 86.1 & 0.092 \\
GAC with posterior propagation & 0.174 & 95.6 & 0.183 & 0.202 & 97.5 & 0.240 & 0.262 & 99.7 & 0.417 \\
\midrule
\multicolumn{10}{@{}l}{\textit{(D) Asymmetric classifier, $N=500$}}\\
CC & 0.153 & 62.4 & 0.071 & 0.154 & 62.9 & 0.071 & 0.156 & 62.3 & 0.071 \\
Calibration proportions & 0.051 & 94.8 & 0.050 & 0.072 & 95.1 & 0.072 & 0.161 & 96.0 & 0.164 \\
PPI & 0.088 & 95.0 & 0.086 & 0.102 & 95.0 & 0.100 & 0.181 & 93.7 & 0.171 \\
GAC & 0.274 & 95.8 & 0.250 & 0.322 & 96.7 & 0.282 & 0.483 & 98.1 & 0.400 \\
GAC with shrinkage & 0.206 & 95.2 & 0.204 & 0.202 & 94.2 & 0.194 & 0.180 & 88.7 & 0.148 \\
MLE & 0.048 & 94.3 & 0.047 & 0.067 & 94.2 & 0.065 & 0.145 & 93.5 & 0.139 \\
Bayesian quantification & 0.048 & 94.4 & 0.047 & 0.066 & 94.7 & 0.065 & 0.136 & 95.3 & 0.137 \\
Bayesian quantification with shrinkage & 0.048 & 94.2 & 0.047 & 0.066 & 93.9 & 0.063 & 0.127 & 90.0 & 0.106 \\
GAC with posterior propagation & 0.245 & 96.0 & 0.253 & 0.266 & 97.1 & 0.288 & 0.289 & 99.2 & 0.433 \\
\bottomrule
\end{tabularx}
\end{table}

\subsection{Simulation with \texorpdfstring{$K=20$}{K=20} classes}
\label{app: k20-simulation}
This simulation spreads the calibration sample over $K=20$ classes, several of them rare, and uses a mild shift instead of the large shift of the five-class simulations. The target prevalence is
\[
\begin{aligned}
\bpi={}&(0.035, 0.040, 0.015, 0.009, 0.004, 0.012, 0.026, 0.072, 0.011, 0.006,\\
&\phantom{(}0.043, 0.170, 0.120, 0.065, 0.055, 0.032, 0.060, 0.091, 0.045, 0.089)^\top.
\end{aligned}
\]
Under matched prevalence, $\brho=\bpi$. Under label shift,
\[
\begin{aligned}
\brho={}&(0.038, 0.043, 0.016, 0.010, 0.006, 0.013, 0.028, 0.070, 0.012, 0.008,\\
&\phantom{(}0.045, 0.156, 0.115, 0.067, 0.057, 0.033, 0.062, 0.088, 0.047, 0.086)^\top,
\end{aligned}
\]
so $\|\brho-\bpi\|_1=0.054$, against 0.60 in the five-class simulations. With $m=1000$, the rarest class has only four to six calibration units in expectation.

\begin{figure}[p]
\centering
\includegraphics[width=\linewidth]{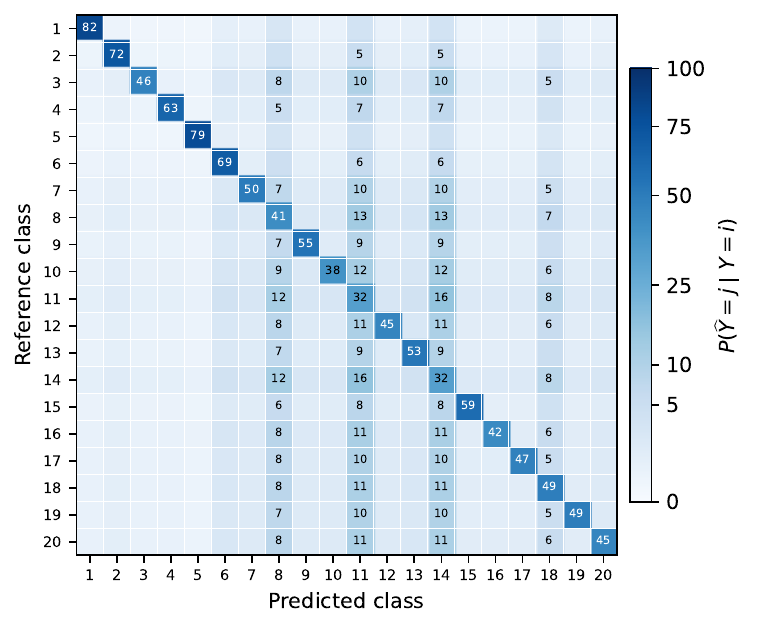}
\captionsetup{labelfont={},textfont={}}
\caption{Confusion matrix for the simulation with $K=20$ classes. Entries of at least 5\% are printed. Most misclassified units go to four classes.}
\label{fig:k20-confusion}
\end{figure}

Both populations share the confusion matrix $M$ in Figure~\ref{fig:k20-confusion}. Per-class accuracy ranges from 0.32 to 0.82 (0.49 weighted by $\bpi$), and 62\% of misclassified units are assigned to classes 8, 11, 14, and 18.

Table~\ref{tab:sim_design} gives the sample sizes and the number of replications, and Table~\ref{tab:k20-results} reports the results.

\subsection{VA sampling design}
\label{app:va_shift}

\begin{figure}[tbp]
\centering
\includegraphics[width=\linewidth,height=0.8\textheight,keepaspectratio]{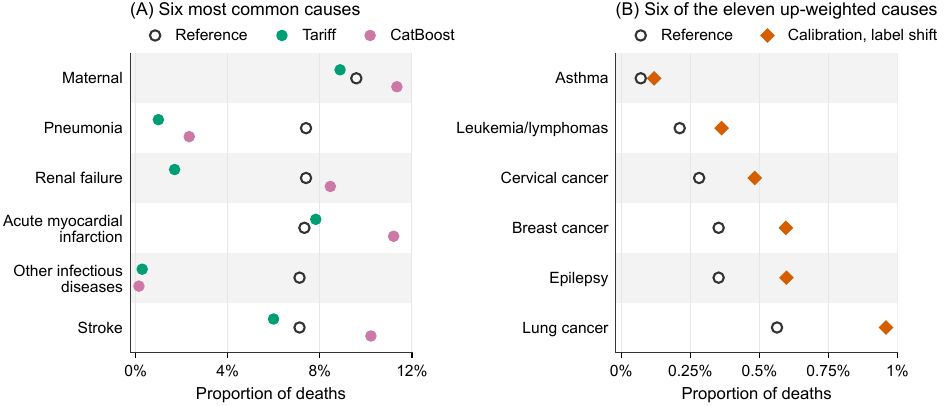}
\caption{Cause-of-death distributions in the UP evaluation pool. (A)~Reference proportions and the proportions predicted by Tariff and CatBoost for the six most common causes. (B)~Reference proportions and the average realized calibration proportions under label shift for six of the eleven up-weighted rare causes; the other five are omitted for space.}
\label{fig:va_overview}
\end{figure}

\paragraph{Sampling design.}
In each replication, we randomly split the 1,419 UP deaths into a target sample of $N=1000$ deaths and 419 remaining deaths. The target sample is the same under both designs within a replication, so the two designs differ only in the calibration sample. Under matched prevalence, the calibration sample is a simple random sample of $m=200$ of the remaining deaths. Under label shift, we draw the 200 calibration deaths one at a time without replacement, selecting each remaining death with probability proportional to $w_i=3$ if its cause $i$ is one of eleven rare causes and $w_i=1$ otherwise, so that deaths from the same cause are equally likely to be selected. The intended calibration prevalence is $\rho_i\propto w_i\pi_i$; because the calibration sample takes about half of the remaining deaths, its realized composition only approximates this. Figure~\ref{fig:va_overview} shows the cause distributions.

\paragraph{Convergence diagnostics of Bayesian estimates.}
Table~\ref{tab:va_shift} reports the results under label shift, using the sampling design above and the two classifiers of Section~\ref{sec:va}. Posterior sampling for Bayesian quantification and its shrinkage variant did not meet the diagnostics in Table~\ref{tab:simulation-audit} in any of the 200 replications, so the table reports no summaries for them. Because the same procedures converged under matched prevalence on the same target samples, we attribute this to weak identification rather than to the sampler.

A plausible explanation is the combination of sparse calibration
information and weak separation of prevalence and misclassification
effects in the unrestricted model.
With $m=200$ calibration records across 34 causes, many
class-specific misclassification probabilities are only weakly
informed by the labeled data.
Without the constraint $\boldsymbol{\rho}=\boldsymbol{\pi}$,
different combinations of $\boldsymbol{\pi}$ and $M$ may produce
similar target prediction proportions $M^\top\boldsymbol{\pi}$.
This can induce strong posterior dependence and make exploration
by the sampler difficult, particularly when classes have similar
prediction distributions.

\begin{table}[tbp]
\centering
\caption{VA results under label shift with two classifiers ($N=1000$, $m=200$, $R=200$). Dashes mark the two joint Bayesian procedures, whose posterior sampling met the convergence diagnostics in Table~\ref{tab:simulation-audit} in none of the 200 replications.}
\label{tab:va_shift}
\footnotesize
\setlength{\tabcolsep}{4pt}
\renewcommand{\arraystretch}{1.08}
\begin{tabular}{@{}lrrrrrrrr@{}}
\toprule
& \multicolumn{4}{c}{Tariff}
& \multicolumn{4}{c}{CatBoost} \\
\cmidrule(lr){2-5}\cmidrule(lr){6-9}
Method
& $\ell_1$ & Cov. & Cov.$_+$ & Width
& $\ell_1$ & Cov. & Cov.$_+$ & Width \\
\midrule
CC
& 0.818 & 31.2 & 35.0 & 0.020
& 0.585 & 53.2 & 46.7 & 0.018 \\
Calibration proportions
& 0.311 & 95.6 & 95.0 & 0.048
& 0.311 & 95.6 & 95.0 & 0.048 \\
PPI
& 0.346 & 93.5 & 93.0 & 0.042
& 0.318 & 92.4 & 91.4 & 0.042 \\
GAC
& 0.789 & 82.2 & 92.4 & 0.076
& 0.781 & 86.3 & 94.9 & 0.087 \\
GAC with shrinkage
& 0.777 & 42.2 & 40.4 & 0.026
& 0.594 & 53.9 & 47.7 & 0.024 \\
MLE
& 0.803 & 47.3 & 53.7 & 0.029
& 0.744 & 48.9 & 55.4 & 0.026 \\
Bayesian quantification
& \textemdash & \textemdash & \textemdash & \textemdash
& \textemdash & \textemdash & \textemdash & \textemdash \\
Bayesian quantification with shrinkage
& \textemdash & \textemdash & \textemdash & \textemdash
& \textemdash & \textemdash & \textemdash & \textemdash \\
GAC with posterior propagation
& 0.538 & 99.8 & 99.8 & 0.166
& 0.642 & 92.7 & 91.7 & 0.144 \\
\bottomrule
\end{tabular}

\medskip
\begin{minipage}{\linewidth}
\footnotesize
\textit{Notes.}
Columns are as in Table~\ref{tab:va_matched}.
\end{minipage}
\end{table}

\end{document}